\documentclass[11pt]{article}
\PassOptionsToPackage{table}{xcolor}
\AtBeginDocument{%
  }

\usepackage{amsmath,amsfonts,graphicx}
\usepackage{epsf}
\usepackage{amsthm}
\usepackage{algorithm2e}
\usepackage{float,xcolor}
\newcommand{\dist}{\mathsf{dist}}
 
\newcommand{\E}{I\!\!E}

  \newcommand{\PLW}{\mathsf{PLW}}
    \newcommand{\LDW}{\mathsf{LDW}}
 
\newcommand{\MaxSAT}{\mathsf{MaxSAT}}
\newcommand{\MinSAT}{\mathsf{MinSAT}}
\newcommand{\MSAT}{\mathsf{\#Monotone-2SAT}}

\newtheorem{proposition}{Proposition}
\newcommand{\Prob}{I\!\!Prob}
\newsavebox{\fmbox}
\newcommand{\eps}{\varepsilon}
\newtheorem{theorem-non}{Theorem}
\newtheorem{lemma}{Lemma}
\newtheorem{definition}{Definition}

\newtheorem{cor}{Corollary}

\usepackage[a4paper, left=3cm, right=2cm, top=2.5cm, bottom=2.5cm]{geometry}

\begin{document}

\title{Statistical constraints, probabilistic repairs and non worst-case approximations}

\author{
Richard Lassaigne\\
\textit{IMJ-PRG, Universit\'e Paris Cit\'e}\\
\texttt{richard.lassaigne@imj-prg.fr}
\and
Michel de Rougemont\\
\textit{IRIF, Universit\'e Paris II}\\
\texttt{mdr@irif.fr}\\\\
}

\date{}

\maketitle

\begin{abstract}
We study data warehouses as relational structures with functional dependencies and introduce statistical constraints that require the distribution defined by an OLAP query to be close to a fixed distribution ${\mathsf d}_r$. 
With key errors in the auxiliary tables, these constraints induce a probabilistic space $\mu$ on the set of repairs where the probability of a repair follows a Gibbs law which depends on the $L_1$ distance between the statistical query evaluated on that repair and the fixed ${\mathsf d}_r$.
We investigate how counting queries that are hard to approximate in the worst case can be approximated in expectation under $\mu$.

We first consider the worst-case approximations based on Hoeffding's inequality and discuss their limitations when several auxiliary tables are involved, in the absence of statistical constraints. We then show that, under any statistical constraint, the resulting probability distribution $\mu$ over repairs is non-uniform. The {\em weights} associated with key errors quantify their impact on a counting query. When these weights follow a {\em Power Law} ($\PLW$) which generalizes the Power Law degree distribution on graphs or satisfy a weaker {\em Law of Decreasing Weights} ($\LDW$), we show that counting queries can be approximated in expectation under $\mu$ using a union of intervals thereby avoiding the exponential dependence on the number of errors.
\end{abstract}


\maketitle


\section{Introduction}

Data warehouses are Relational Databases with functional dependencies defining an OLAP 
  (OnLine Analytical Processing) schema and statistical queries  defined with the Aggregation operators {\em Count} or  {\em Sum},  are called OLAP queries. 
A statistical query of dimension $d >0$ is a function which takes a finite structure $I_n$ as input and returns a distribution $ {\mathsf d}(x_1,...x_d)$ on the domain of $I_n$. Given a distance $\dist$ between two distributions, a  {\em statistical constraint} is a relation between two distributions $ {\mathsf d}_1, {\mathsf d}_2$, expressed either as an equality ${\mathsf d}_1={\mathsf d}_2$ or as a proximity condition, $\dist({\mathsf d}_1,{\mathsf d}_2)< \eps$ for a given distance $\dist$.

 A   statistical constraint   expresses the requirement that the result of a specific OLAP query of arity  $r$ be close to a predefined distribution $ {\mathsf d}_r$.  For example, the {\em unary distribution of Sales per Country} is close to a fixed distribution such as $(U.S  ~50\%, U.K. ~30\%, Mexico ~20\%)$. This reference distribution $ {\mathsf d}_r$ may be obtained from an  {\em Oracle data warehouse} where  $ {\mathsf d}_R(c)$ is the result of the corresponding statistical query. Alternatively, it may be generated  by a prediction tool trained on a collection of such reference distributions, viewed as samples. It then constructs a fixed multidimensional distribution which we call the reference distribution ${\mathsf d}_r$.

A statistical constraint is a framework which defines preferences: structures  whose statistics are close to some predefined distribution are preferred.  In the context  of data with errors and potential repairs, this means that repairs satisfying a statistical constraint more closely should be preferred to those that deviate further from it. 
We formalize this preference by defining a probability distribution $\mu$ on the  repairs $R_i$, assigning to each repair a Gibbs law, i.e. a probability proportional to
  $\exp^{-\dist({\mathsf d}_{R_i},{\mathsf d}_r)}   $ where the distance $\dist$
 is the $L_1$ distance between two distributions, ${\mathsf d}_{R_i}$ the result of a statistical query $Q$ on $R_i$ and the reference distribution ${\mathsf d}_r$. We first prove that any statistical constraint induces  a
  non-uniform distribution  $\mu$ on the repairs.

When  the  repairs follow such a  distribution $\mu$, we study approximate solutions to counting queries with respect to $\mu$ rather than under the worst-case. This approach generalizes  the {\em stochastic approximation} for decision problems over a probability distribution, defined in \cite{MR21}.  A randomized algorithm $A$ whose internal choices follow a distribution $\Omega$, is considered correct if the probability of obtaining the correct answer, taken over the joint probabilistic space $\mu*\Omega$ is greater than $1-\delta$.
A typical example is the class of graphs with a power law degree distribution. For this class, problems that are  NP-hard and difficult to approximate in the worst case admit  sublinear-time algorithms in this stochastic setting \cite{MR21}. 

In our setting, we approximate  counting queries by a union of small intervals with high probability on $\mu$.  In the worst-case, the approximation would be a single interval which includes all possible values over the repairs. This leads to a substantially different picture from that provided by the worst-case complexity: a Consistent Query Answering problem that is hard in the worst case may become significantly easier when statistical constraints are taken into account. 

Our main contributions are as follows:  
\begin{itemize}
\item We first investigate the worst-case setting,  without statistical constraints. 
Theorem \ref{app} presents an approximation method  for counting queries based on Hoeffding's inequality in the simple case of a single auxiliary table. Theorem \ref{aa} establishes a weaker approximation in the case of two auxiliary tables because of the dependencies of the possible corrections and  shows the limits of this approach. In Appendix \ref{sth}, we prove that with two auxiliary tables, certain other problems become $\#$P hard,   Theorem \ref{non-approx}.

\item    We then consider   data warehouses satisfying statistical constraints. In   Theorem \ref{nu} we prove that the resulting probability distribution over repairs is non-uniform. 
 Under either the  Power Law  $\PLW$ hypothesis or the  weaker {\em  Law of Decreasing Weights} $\LDW$, we show that counting queries can be approximated in expectation by a union of intervals, Theorem \ref{ske} and \ref{ske1}. 
\end{itemize}
The difference between the two approaches can be illustrated by considering a counting query $Q_1$, used in our example. In the worst-case setting, its possible answers may form an interval such as $[2,6]$. Under a statistical constraint, however, the answer is either $[6, 6+\eps]$ or $[2,2+\eps]$ with high probability with respect to $\mu$. Thus, the two approaches provide fundamentally different ways of dealing with computationally hard problems. The number of possible intervals is directly linked to the concentration of the distribution $\mu$.

The paper is organized as follows. Section 1 introduces the main definitions and presents our running example. Section 2 defines statistical queries and constraints, Consistent Query Answering problems, and the weights associated with counting queries. Section 3 investigates classical approximation methods in the worst-case setting. Section 4 addresses the setting with statistical constraints: we first establish that the induced distribution $\mu$ is non-uniform and then show how to approximate counting queries in expectation with respect to $\mu$, under either the $\PLW$ or the $\LDW$ hypothesis. 

Appendix \ref{sa} provides further details on the worst-case approach. Appendix \ref{cons} studies the case of two specific statistical constraints  of dimension $1$ and dimension $2$. We compute the probabilities of the corresponding distribution $\mu$.  Appendix \ref{apr} describes the probabilistic partitions that can be used to define each repair by generalizing the classical partition model in relational databases \cite{S87}.

\subsection {Related work}

Preferences in databases play a central role when inconsistencies arise, particularly in distinguishing among alternative repairs \cite{F07,S09,K16,F14,K20}.
Repairing inconsistent databases is a computationally challenging problem. Holoclean \cite{H17} proposes several approaches to this problem and provides practical implementations. In contrast, our paper focuses exclusively on the computational complexity of the problem in a simplified setting. We consider a large data warehouse linked to auxiliary tables through functional dependencies, where inconsistencies arise from errors in the keys of the auxiliary tables. We resolve these inconsistencies by removing minimum sets of tuples.

In \cite{DK19}, the authors propose a SAT-based approach to determine whether an answer to a unary query is consistent. They establish a polynomial-time reduction from this problem to an unsatisfiability problem. In \cite{DK21a,DK22}, they extend this approach to consistent query answering for aggregation queries. By reducing the problem to $\MaxSAT$, they determine the range of possible answers to such queries; this approach is presented in Appendix \ref{maxsat}. In contrast, our approach computes a union of small intervals that contains the answer with high probability with respect to a probability space defined by statistical constraints.

In \cite{L18,C22}, the authors introduce {\em repairing Markov chains}  to define a probability space over database repairs and study how to approximate the probability that a Boolean query is true. We extend this line of work in two complementary directions. First, we define probabilities directly in terms of the distance between two distributions. Second, we investigate counting queries in the context of data warehouses where statistical queries are related to probabilistic models studied in \cite{K99}.

\subsection {Main definitions}

We first define an OLAP Schema, statistical queries and constraints,  counting queries and key errors. We then define the approximation of a counting query on a distribution $\mu$.

\begin{definition}
An OLAP Schema ${\mathcal S}$  is  a  database schema $\mathcal{R}$ with a tree structure ${\mathcal T}$ where internal nodes are sequences of attributes of auxiliary relations, edges define functional dependencies between two sequences of attributes. The root is the sequence of attributes of the 
{\em data warehouse}, a relation with insertions only. 
\end{definition}

We consider key errors only in the auxiliary relations, as they are common in data exchange settings. Errors, denoted by $e_1,e_2,\ldots,e_m$, are said to be parallel if they occur in relations belonging to different branches  of ${\mathcal T}$, and serial if they occur in relations belonging to the same branch.

In the OLAP terminology, the leaves of ${\mathcal T}$ consisting of a single attribute are called dimensions. In this paper, we refer to them as  {\em analysis variables} . The dimension of an OLAP query is the number of its analysis variables. The measures are the numerical attributes of the data warehouse table.
 \begin{figure}[ht]
\includegraphics[width=80mm]{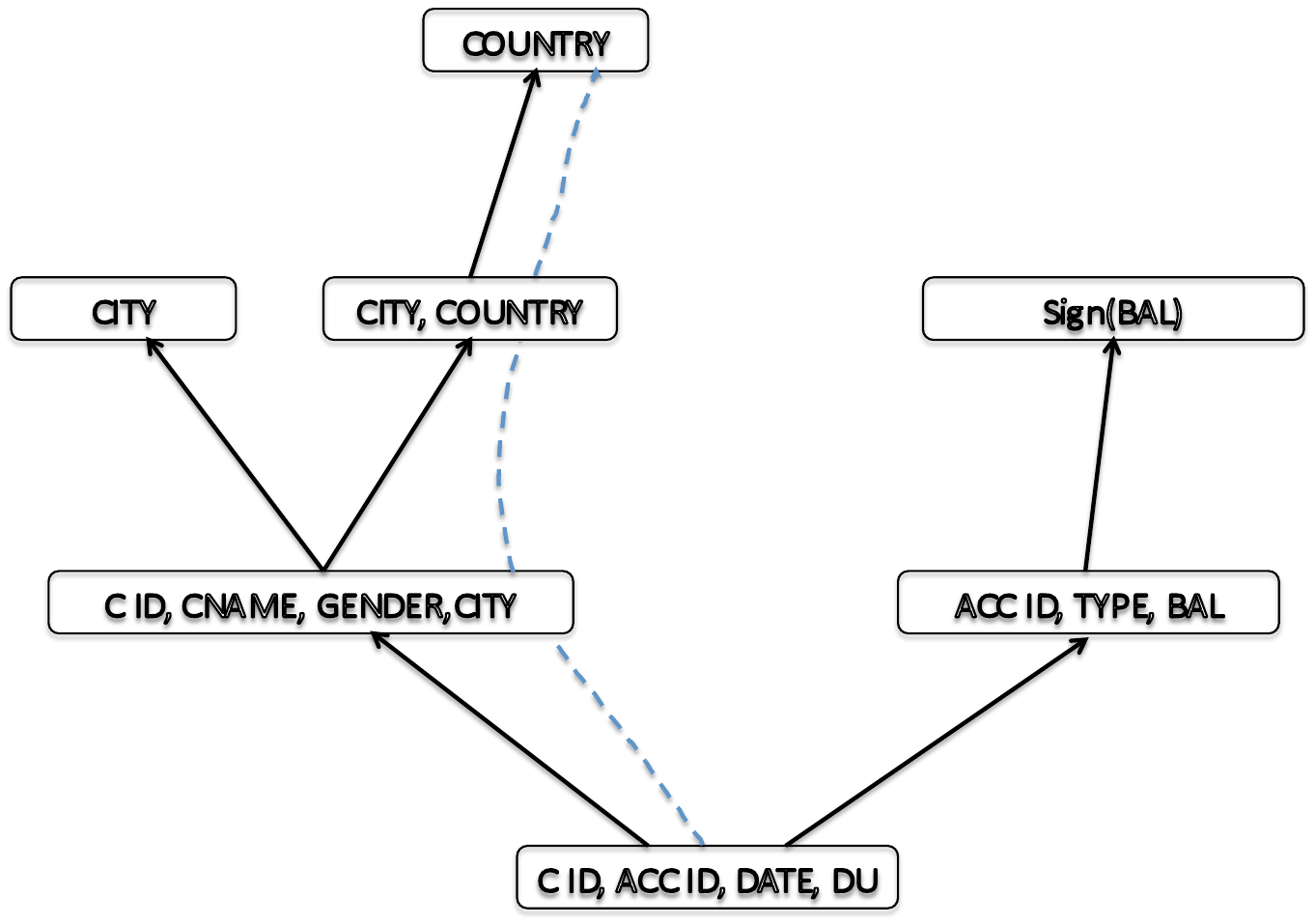}
\caption{OLAP Schema for the example of table \ref{ex}, edges are functional dependencies between nodes labelled as sequences of attributes. The dotted line is a path $\pi$ in the tree from the root to an analysis variable.}
\label{solap}
\end{figure}
The finite structures $\mathcal{I}$ have  multiple domains $D_1, D_2,...D_p$ as input and a multidimensional distribution takes some of the domains $D_i$ as support.   In this paper $\dist$ is the $L_1$ distance between two distributions.

\begin{definition}\label{sqsc}
A  {\em statistical query} $Q^s$ takes a finite structure $\mathcal{I}$  of a schema ${\mathcal S}$  as input and returns a multidimensional distribution ${\mathcal D}$ on some of the analysis variables on domains $D_i$.  
The projection  $Q^s(a_1,...a_d)$ of  a statistical query $Q^s$ of dimension $d$  is the probability that $A_i=a_i$ for $i=1,...d$, an elementary event. A {\em  counting query} is the projection of a statistical query multiplied by the number of selected tuples in the data warehouse. 
\end{definition}

A statistical query is also called {\em an OLAP query} and we write $Q^s$ for a statistical query on a domain of size $s$ and $Q$ for a counting query. On a structure $\mathcal{I}$, we write $[Q^s]^{\mathcal{I}}$  for the distribution on $\mathcal{I}$ and $Q^{\mathcal{I}}$  for the numerical value of the counting query $Q$ on $\mathcal{I}$.
For the data warehouse of table \ref{ex} which follows the schema  of figure \ref{solap}, $Q_1^s$ is the distribution of {\em number of visits of customers per City}, a unary distribution which we also write $Q_1^s(c)$. The {\em number of visits of customers who live in L.V. (Las-Vegas)} is the  counting query $Q_1$ which is $Q_1^s(L.V) *n$ where $n$ is the total number of tuples, $n=7$ in table \ref{ex}.  The selection of a statistical  query may define a subset of the tuples  and an associated counting query will multiply the probability of a projection by the size of that subset.
Section \ref{cqd}  includes statistical queries of dimension two.

\begin{definition}\label{sqsc}
 A {\em statistical constraint} is a relation between a  statistical query and a fixed distribution, either equality or $\eps$-proximity for a certain distance $\dist$ between distributions.
\end{definition}

Each tuple $t$ of the data warehouse  contains foreign keys values $k_1,...k_l$ which appear in some auxiliary table.  An {\em error} or a key error is a key value $k_i$ which appears in different tuples of an auxiliary table. Each tuple is a possible choice of the key.

\begin{definition}
A foreign key value $k_i$ is  an {\em error} for a counting query $Q$ if  $k_i$  appears in a tuple
$t$ of the data warehouse and 
 in a relation $R$ on the path $\pi$ with several choices such that the choice of tuple modifies the value of $Q$. A tuple
$t$ of the data warehouse is {\em error prone} for $Q$ if $t \in \sigma$ and one of the foreign keys of $t$ is error prone.

\end{definition}
In section \ref{acqnu}.
 we define a probabilistic space $\mu$ on the repairs where the probabilities are directly linked to the distances between the reference distribution and the distribution given by a statistical query.   We then study the $(\eps,\delta)$-approximation of Counting queries  in this framework, where $\delta \leq 1$ but $\eps$ might be greater than one, using the following definition:

\begin{definition}\label{acq}
A  {\em Counting query} $Q$ is $(\eps,\delta)$-approximable on $\mu$ if there exists an  integer $p$ and an algorithm $A$ with probabilistic choices in $\Omega$ which computes values $a_1,...a_p$  such that for all $\mathcal{I}$, for an additive error:
$\Prob_{\mu*\Omega }[ Q^{\mathcal{I}} \in [a_1, a_1+\eps] \vee  [a_2, a_2+\eps] \vee ... [a_p, a_p+\eps] ] > 1 -\delta$ and for a mutlipicative error:
$\Prob_{\mu*\Omega }[ Q^{\mathcal{I}} \in [a_1, a_1(1+\eps)] \vee  [a_2, a_2(1+\eps)] \vee ... [a_p, a_p(1+\eps)] ] > 1 -\delta$ 
\end{definition} 

In section \ref{acqbd}, we present such an additive approximation with a simple deterministic algorithm. In that case, the simplified condition can be written:

$$\Prob_{\mu }[ Q^{\mathcal{I}} \in [a_1, a_1+\eps] \vee  [a_2, a_2+\eps] \vee ... [a_p, a_p+\eps] ] > 1 -\delta$$

\subsection{Data warehouse example}\label{bd-data}

 We modify the example given in \cite{DK22}. The data warehouse is the 
{\em Visits} table which  uses foreign keys from the tables {\em Customer, Account, Geography} in table \ref{ex}. Suppose inconsistent values for the CID key C2 in the table {\em Customer}, for the ACCID key A3 in the table {\em Account} and for the CITY key L.V. in the table {\em Geography}. This situation is very common when distinct sources of data exchange with a data  warehouse.  The tuple $f_2$ of the {\em Customer} table may come from one source and the tuple $f_3$ may come from another source.

For a counting query $Q$,  the table {\em Visits}$_0$ without errors consists  in the tuples which are not error prone for $Q$. The answer to $Q$ is the sum of a fixed value $C$ obtained on {\em Visits}$_0$ plus some random variable which depends on the possible repairs.

\begin{table}[ht]
\centering
\begin{minipage}{0.48\textwidth}
\centering
{\small Customer}
\begin{tabular}{| l l l l l |}
\hline
CID & CNAME & GENDER & CITY & \\
\hline
C1 & John & M & L.A. & $f_1$\\
\rowcolor{gray!20}
C2 & Mary & F & L.V. & $f_2$\\
\rowcolor{gray!20}
C2 & Mary & F & S.F. & $f_3$\\
C3 & Don & M & L.V. & $f_4$\\
C4 & Jen & F & L.A. & $f_5$\\
\hline
\end{tabular}
\end{minipage}
\hfill
 \begin{minipage}{0.48\textwidth}
\centering

{\small Account}

\begin{tabular}{| l l r r |}
\hline
ACCID & TYPE & BAL & \\
\hline
A1 & Checking & 900 & $f_6$\\
A2 & Checking & -1000 & $f_7$\\
\rowcolor{gray!20}
A3 & Saving & 1200 & $f_8$\\
\rowcolor{gray!20}
A3 & Saving & -100 & $f_9$\\
A4 & Saving & -300 & $f_{10}$\\
\hline
\end{tabular}
\end{minipage}
\end{table}
\begin{table}[ht]
\centering
\begin{minipage}{0.32\textwidth}
\centering
{\small Geography}
\begin{tabular}{| l l l |}
\hline
CITY & COUNTRY & \\
\hline
L.A. & U.S. & $f_{11}$\\
\rowcolor{gray!20}
L.V. & U.S. & $f_{12}$\\
\rowcolor{gray!20}
L.V. & Mexico & $f_{13}$\\
S.F. & U.S. & $f_{14}$\\
\hline
\end{tabular}
\end{minipage}
\begin{minipage}{0.64\textwidth}
\centering

{\small \bf Visits}

\begin{tabular}{| l l l l l |}
\hline
CID & ACCID & DATE & DURATION & \\
\hline
C1 & A1 & Jan 1. & 15mn & $f_{15}$\\
C2 & A2 & Jan 2. & 30mn & $f_{16}$\\
C2 & A2 & Jan 2. & 20mn & $f_{17}$\\
C3 & A4 & Jan 3. & 45mn & $f_{18}$\\
C2 & A3 & Jan 5. & 30mn & $f_{19}$\\
C2 & A3 & Jan 6. & 10mn & $f_{20}$\\
C3 & A2 & Jan 7. & 10mn & $f_{21}$\\
\hline
\end{tabular}
\end{minipage}
\vspace{1cm}
\caption{{\bf Visits} is the data warehouse, with {\em Customer}, 
{\em Account} and {\em Geography} as auxiliary tables, following the Schema ${\mathcal S}$ in Figure \ref{solap}. 
Cities are L.A. (Los-Angeles), L.V. (Las-Vegas) and S.F. (San-Francisco). Shaded areas show the key errors.}
\label{ex}
\end{table}

 \section{Preliminaries}
Let $\mathcal{K}$ be a class of finite structures  $\mathcal{I}$ and  a distance $\dist$ between structures. A constraint is a logical formula $\varphi$ which defines a subclass 
$\mathcal{K'}$  of finite structures  $\mathcal{I'}$ which satisfy $ \varphi$. The distance of $\mathcal{I}$ to $\varphi$  is:
$\dist(\mathcal{I},\varphi)=Min_{\mathcal{I}'\models \varphi} \dist(\mathcal{I},\mathcal{I}')$.
 If 
$\mathcal{I} \not\models \varphi$, then a {\em repair} of $\mathcal{I}$ for $\varphi$ is a structure $\mathcal{I}'$ which satisfies the constraint with a minimal distance from $\mathcal{I}$, i.e. $\dist(\mathcal{I},\mathcal{I}')=d$ and no structure $\mathcal{I}''$ at distance $d-1$ from $\mathcal{I}$ and $1$ from $\mathcal{I}'$ satisfies the constraint.
In this paper, the distance is based on the {\em deletion } of a tuple. 
\subsection {Definable statistical queries} \label{cqd}

 Let ${\mathcal L}$ be a logic on a class ${\mathcal K}$ of finite structures with several domains. Consider a  First-order  $\Sigma_1$ formula in ${\mathcal L}$
 $\psi(x) $ with a free variable $x \in D$ and some existential quantifier. We introduce a generalized quantifier $\%$ which  associates a distribution to a formula with free variables. We may have several domains, we  write: $\; \; ~~\psi(x \in D ):~\exists y \in D' ~~\varphi(x,y)~~~~\; \; $
  to specify that $x$ ranges over  $D$ and $y$ ranges over $D'=  \{1,2...n\}$.  We say that $\psi(x)$ is {\em separating} on a  relational structure  $\mathcal{I}=(D,D', R_1,...R_k)$ if 
  the sets $W_a=\{b ~:~\varphi(a,b) \}$ are disjoint for each $a \in D$. 
  If there is a functional dependency $y \rightarrow x$, then  $\psi(x)$ is always {\em separating} because each value $y$ associates a unique $x$. In the case of a Schema ${\mathcal S}$, $y$ is the sequence $y_1,y_2, ...y_l$ for a tuple $t=(y_1,y_2, ...y_l)$ of the data warehouse and the functional dependencies on the analysis variables $x_1,x_2, ...$  guarantee that the formulas are separating.
A {\em counting  formula} $ \psi_c(x)$  defines the function which associates to each 
   $a\in D$  the  number of values for $y$ and we write:
$\psi_c(x): \#y  ~~\varphi(x,y) ~~~~ {\rm and   } ~~~~[\psi_c(a)]^{\mathcal{I}}:\mid \{ b: ~\varphi(a,b)\}\mid$. In general, we have several variables such as   $y_1, y_2, y_3, y_4$ for the tuples of the table {\em Visits} of table  \ref{solap}.

  When the formula $\psi(x)$ is separating for the domain $D$ of cardinality $m$, we  can  
  introduce the {\em distribution  formula} $ \psi(x)$ which defines the distribution $Q^s$ of values for $x\in\{a_1,..,a_s\}$ where $s$ is the {\em size} of the domain $D$ of $x$:
   $$\psi(x): \%y  ~~~~\varphi(x,y) ~~ {\rm and   } ~~~~~[\psi(a)]^{\mathcal{I}}=[\psi_c(a)]^{\mathcal{I}}/n$$
    where $n$ is the size of $D'$, the domain of $y$. In our setting, $n$ is the number of selected tuples of the data warehouse. If  $\psi(x_1)$ is separating for the domain $D$ then $\sum_a \psi(a)=1$ and $\psi(x)$ is a 1-dimension distribution. In general we may have $\psi_d(x_1,x_2,...x_d)$ for a distribution of dimension $d$ and $y_1,...y_k$ to identify each tuple of the data warehouse. If the free variables are analysis variables, then the distributions are well defined because 
   $ y_1,...y_k \rightarrow x_1,x_2,...x_d$. 
   \begin{definition}\label{dsq}
A statistical query $Q^s$ over $\mathcal{S}$ is   {\em definable in ${\mathcal L}$} if there exists a distribution formula $\psi(x_1...x_d)$ in ${\mathcal L}$ where each $x_i$ is an analysis variable and for all structure $\mathcal{I}$,  we have  $[Q^s(x_1...x_d)]^{\mathcal{I}}=[\psi(x_1...x_d)]^{\mathcal{I}}$.
   \end{definition}
  The distributions would not be well defined without the functional dependencies. In the case of the operator $\sum$, there is a function $f$ with associates a numerical value to $y$. The counting formula associates $\sum(f(y))$ and the  distribution formula gives its relative value.
   Statistical constraints can also be defined on classes of words and graphs, where other functional dependencies lead to natural statistical queries.

Consider the Schema of section \ref{bd-data} and assume that $x,y,t,d$ are the variables associated with a tuple $t$ of the {\em Visits} table, whereas $x,z,g,c$ are the variables associated with a tuple $t$ of the {\em Customer} table and $y,p,b$ are the variables associated with a tuple $t$ of the {\em Account} table.
Consider the statistical queries defined by distribution conjunctive formulas:

$\bullet ~~ Q_1^s $: number   of visits per City.

$Q_1^s(c): \%(x,y,t,d) ~~\exists z,g~~ Customer(x,z,g,c)\wedge Visits(x,y,t,d)$

In this case, the size $s$ of the domain $D$ is $3$ and the dimension is $1$.

$\bullet~~ Q_2^s$ number of visits per Bal,City.

Let $b$ the variable ranging over the Balance (BAL) domain and $sb=\pm 1$ for the sign of $b$.

$Q_2^s(sb,c): \%(x,y,t,d) \exists z,g,p,b~~ Customer(x,z,g,c)\wedge Visits(x,y,t,d)
\wedge Account(y,p,b)\wedge sb=sign(b)$

In this case,  $s_1=2 $ for the sign of BAL and  $s_2=3$  for the domain City. The dimension is $2$.  The variables  $sb$ and $c$ are 
analysis variables in the distribution formula for $Q_2^s(sb,c)$.

Examples of {\em  counting queries}, projections of statistical queries  multiplied by the number of selected tuples in the data warehouse are:
 
$Q_1$ which is $Q_1^s(L.V.)*n$: the number of visits of customers who live in L.V. (Las-Vegas),

$Q_2$ which is $Q_2^s(-1,L.V.)*n$: the number of visits of customers who live in L.V. and whose accounts have a  negative Balance.

Not all first-order formula  with free variables are distribution formulas. For a statistical query and a counting query using the $\sum$ operator, the number $n$ of tuples is replaced by the total sum of the measure ($\sum_i t.DURATION$):

$\bullet~~ Q_3^s$: the sum of DURATION of visits of customers per City.

$Q_3$  which is $Q_3^s(L.V.)*\sum_i t.DURATION$: the sum of DURATION of visits of customers who live in L.V. (Las-Vegas).\\

 A counting query can be defined by an SQL formula such  as: $Q:= Select~ f(A)~From~T(R_1,...R_k, A)$,
  where $f(A)$ is one of the operators $Count(\star),~Count(A),~Sum(A)$, and $T(R_1,...R_k,A)$ is the relation returned by 
  a selection formula $T$.  The  formula $T$ defines
   a first-order formula $\varphi$ with the free variables of the data warehouse relation ($(x,y,t,d)$ in our example).  The selected tuples are then definable and we can apply the $\%$ quantifier  ($\%(x,y,t,d)$ in our example) to a conjunctive query using $\varphi$ and the auxiliary relations.   The SQL instruction $GROUP~BY ~Z$ defines the statistical queries, i.e. the distributions. 
\subsection {Consistent Query Answering on relational databases}

Let $\mathcal{S}$ be a database schema and let $\Sigma$ be a set 
of integrity constraints on $\mathcal{S}$. An $\mathcal{S}$-instance $\mathcal{I}$ is consistent if $\mathcal{I } \models \Sigma$; otherwise, $\mathcal{I}$ is inconsistent. 

The CQA (Consistent Query Answering) problem for a boolean query $Q$ decides if $Q$ is true for all repairs. 
Chomicki \cite{C07} proved that for Conjunctive queries and primary key Functional Dependencies (FDs),  CQA is co-NP-complete.
Given a general query $Q$  and $t$ a tuple of values of arity $r$ of an instance $\mathcal{I}$, $t$ is said to be a {\em consistent answer to $Q$ on $\mathcal{I}$ with respect to $\Sigma$} if $t \in Q^{\mathcal{J}}$ for every repair $\mathcal{J}$ of $\mathcal{I}$. The set $Cons(Q,\mathcal{I},\Sigma)$ denotes all consistent answers to $Q$ on $\mathcal{I}$ with respect to $\Sigma$. For a Counting query $Q$ we are looking for the set of answers $Q^{\mathcal{J}}$ for every repair $\mathcal{J}$ of $\mathcal{I}$.
\subsection {Weights}
For a statistical query $Q^s$, errors can involve one key error $k_i$ of an auxiliary table or several keys $(k_i,k_j)$ of different auxiliary tables. The {\em weight} $\Delta_i$ of $k_i$ is the number of tuples $t$ 
of the data warehouse of the form $(k_i, k', {\rm date,~duration})$ where $k'$ is not a key error. The {\em weight} $\Delta_{i,j}$ of $(k_i,k_j)$ is the number of tuples $t$ 
of the data warehouse of the form $(k_i, k_j, {\rm date,~duration})$ where both $k_i,k_j$ are  key errors.

For the query $Q_2^s$,   we have the following key errors: single keys $C2$ and $ A3$ and the double keys $(C2, A3)$ with $\Delta_{C2}=2$, 
$\Delta_{A3}=0$, $\Delta_{(C2, A3)}=2$.

In a similar way, a statistical query using the analysis variable {\em Country} will have the following weights: 
$\Delta_{L.V.}=2, ~~\Delta_{(L.V., C2)}=2,  ~~\Delta_{(L.V., C2, A3)}=2$.

In Appendix \ref{cons}, we give two  examples of statistical constraints, based on $Q_1^s(c)$ and $Q_2^s(sb,c)$. For statistical queries with the $\sum$ operator, $\Delta$ is the sum of the measures. For the query 
$Q_2^s$ and the DURATION measure, $\Delta_{C2}=30+20=50mn$, $\Delta_{A3}=0$ and $\Delta_{(C2,A3)}=40$.

 \section {Worst-case approximation of counting queries}  \label{acq}
 
 Assume the data warehouse has $n$ tuples and the two auxiliary tables with key errors have $n_1$ and $n_2$ tuples. There are  $m$ errors where each error $e_i$ has two possible corrections, hence $2^m$ possibilities. Can we approximate counting queries avoiding this exponential dependency? A first approach to  approximate a counting query $Q$ is to assume that each error $e_i$ for $Q$ selects {\em independently} the first choice with probability $p_i$ and the second choice with probability $1-p_i$. Let $\Omega$ the probabilistic space defined by these independent choices. An approximation for $Q$ is an interval $[a,b]$ such that $\Prob_{\Omega}[ Q^{\mathcal{I}} \in [ a,b]~~] > 1-\delta$ where $1-\delta$ is the confidence  parameter. The method should work for all $\Omega$ and $\mathcal{I}$ so we use the {\em worst-case} qualification.
 For  a counting query $Q$,  the analysis variables may belong to  one table or to several tables. In the first case,  in section \ref{1t},  we give an  approximation for a counting query, whereas in the second case, in section \ref{st}, we show that the problem is harder because of the dependencies and we need some additional hypothesis.
 
 In general,  the result of the counting query $Q$ on the data warehouse is a constant $C$, the result without the  error-prone tuples, plus some random variable $Y$, where $Y$ depends on the $\Delta_i$.
If $C >> \sum_i \Delta_i$,  the impact of the corrections is low and   if $C \simeq \Delta_i$ the impact of the corrections is high. In the {\em low impact regime}, if $C> 10.\sum_i \Delta_i$, then    $C \leq Q^{\mathcal{I}} \leq C+ \sum_i \Delta_i \leq 1.1 . C$.
 In the  {\em high impact regime}, $C $ is close to the largest $ \Delta_i$ and we apply Hoeffding's analysis in the case of one table with errors. The case of several tables is analyzed in the next subsection.
 
\subsection {One auxiliary table}\label{1t}
Consider the counting query $Q_1$ as in section \ref{cqd}. We have one error in the Customer table: a violation of the key constraint $C2$. There are two choices for the correction: for the first choice, the number of answers to the query increases by $\Delta =4$ and by $0$ for the second choice.  In the general case, there are $m$ independent errors and the independence hypothesis implies a concentration around the mean.

\begin{theorem-non} \label{app}
Let $Q$ be a counting query on a data warehouse, using the Count operator and errors in a single auxiliary  table. There exist values $a,b$ such that  $ \E[ Q^{\mathcal{I}}] = (a+b)/2$ and for any $I$:
$$\Prob[ Q^{\mathcal{I}} \in [ a,b]~~] > 1-\delta$$
\end{theorem-non}
\begin{proof}
Let $C$ be the value $Q$ on the data warehouse without the error prone tuples. For each  error $e_i$, the counting query  $Q$  may increase by  $\Delta_i$.
The expectation of   $Q^{\mathcal{I}}$ is: $\E[ Q^{\mathcal{I}}]=C+ \sum_{i=1}^m p_i.\Delta_i $.
The classical Hoeffding's inequality asserts that if  $X_1, \cdots , X_m$ are independent random variables with bounded values $X_i   \in [0, \Delta_i]$ and $Y=X_1 +X_2+...X_m$, then:
$\Prob(\mid Y - \E[Y] \mid >t) \leq  2.\exp^{-2t^2 / (\sum_{i=1}^m (\Delta_i)^2)}$.
In our setting $Q^{\mathcal{I}}=C+Y$, the sum of  $m$ Bernoulli independent random variables, because the errors are independent:
$\Prob(\mid Q^{\mathcal{I}} - \E[Q^{\mathcal{I}}] \mid > t) \leq  2.\exp^{-2t^2 / (\sum_{i=1}^m(\Delta_i)^2)}=\delta$.
Hence :
$$2t^2 / (\sum_{i=1}^m (\Delta_i)^2)=\ln(2/\delta)  ~~~~{\rm and}~~~~t= \sqrt{1/2 (\sum_{i=1}^m (\Delta_i^2) \cdot \ln(2/\delta)}$$

Let $a=  C+ \sum_{i=1}^m p_i.\Delta_i  - t$ and $b=C+ \sum_{i=1}^m p_i.\Delta_i  +  t$, then:

$\Prob[Q^{\mathcal{I}} \notin [ a,b]]=\Prob(\mid Q^{\mathcal{I}} - \E[Q^{\mathcal{I}}] \mid > t)  \leq \delta$ and
$\Prob[ Q^{\mathcal{I}} \in  [ a,b]] > 1-\delta$.
\end{proof}

Notice that the mean depends on the $p_i$ but the interval width $t$ does not.
Without any statistical constraint, we take the uniform distribution, i.e. $p_i=1/2$. With a statistical constraint, the $p_i$ become dependent and non-uniform, see  section \ref{sc-section}. 
As an example let $Q_1$: {\em the number of visits of customers who live in L.V}.
We can approximate $Q_1$, assuming errors on the Customer table as in section \ref{bd-data}.  In this case  $\Delta_1=4$ and  $C=2$, as the table
{\em Visits}$_0$  without errors has only three tuples but only 2 tuples for a selection on the city "L.V.". Assume $p_1=0.5$ (no statistical constraints),  then $\E[Q^{\mathcal{I}}] =2+4*0.5=4$. 
If $\delta =10^{-1} $ then $\ln(2/\delta)\simeq 3$ and
$$t= \sqrt{ (\Delta_1)^2 \cdot \ln(2/\delta)/2}=\sqrt{3/2}.4 \simeq 4.88$$
Hence the interval $ [ a,b]=[\E[Q^{\mathcal{I}}]  -t, \E[Q^{\mathcal{I}}] +t] \simeq [0, 8.88]$ includes the Min-Max interval $[2,6]$, hence useless.
If we assume however $m=10$, i.e. $10$ independent errors with the same parameters 
$\Delta_i=\Delta=4$, then the Min-Max interval is $[2,42]$.
For all $p_i=0.5$, then $\E[Q^{\mathcal{I}}]=2+20=22$ and:
$$t= \sqrt{m (\Delta_1)^2 \cdot \ln(2/\delta)/2}=\sqrt{3/2}.\sqrt{10}.(\Delta_1) =\sqrt{3/2}.\sqrt{10}.4 \simeq 15$$
Hence the interval $ [ a,b]=[7, 37]$, is included in the  Min-Max interval $[2,42]$. In general, the size of the Min-Max interval is $m.(\Delta)$, whereas the size of the interval for the approximation is:
$2.t= \sqrt{2 \cdot \ln(2/\delta)} \cdot\sqrt{m} (\Delta)$,
both independent of the $p_i$.

\subsection {Several auxiliary  tables}\label{st}

  
 Consider two  tables on two different paths of the OLAP Schema and $e_i$ some error on the first table and $e_j$ an error on the second table. 
 Let $X_{i}\in [0,\Delta_{i}]$, (resp. $X_{j}\in [0,\Delta_{j}]$) as in section \ref{1t} and $X_{i,j} \in [0,\Delta_{i,j}]$ depending on the correction of the error $e_i$ and $e_j$.
 The result $Q^{\mathcal{I}}$ of a counting query $Q$ such as $Q_2$, is $Q^{\mathcal{I}}= C+Y+\sum_{i,j} X_{i,j}$ where
 $Y=\sum_{i=1...m_1}~X_{i}+\sum_{j=1...m_2}~X_{j}$ where $m_1$ (resp. $m_2$) is the number of errors in the first (resp. second) table, and $m=m_1+m_2$. The random variable $X_{i,j} \in [0,\Delta_{(i,j)}]$ is a  random variable dependent on $X_i$ and $X_j$ and we can't directly apply the Hoeffding bound as in the case of one table. We can generalize theorem \ref{app} only if  the  $ \Delta_{(i,j)}$, i.e. the dependencies are not too large.

The  parallel errors $e_i$ in the first table and $e_j$ in the second table are $\gamma$-small if:
$$ (\sum_{i,j}  \Delta_{(i,j)} )^2 \leq \gamma.(\sum_{i}  \Delta_{i}^2 + \sum_{j}  \Delta_{j}^2 )$$

\begin{theorem-non} \label{aa}
Let a data warehouse with  two auxiliary tables such that the parallel errors are $\gamma$-small. For a counting query $Q$  there exist $a,b$ such that 
$\Prob[ Q^{\mathcal{I}} \in [ a,b]~~] > 1-\delta$.
\end{theorem-non}

\begin{proof}

With $C$ and $Y$ as in theorem \ref{app} $Q^{\mathcal{I}}= C+ Y+\sum_{i,j} X_{i,j}$
where $X_{i,j} \in [0,\Delta_{(i,j)}]$ is a dependent random variable for the tuples with key errors $k_i$ and $k_j$. By  hypothesis 
 $ \sum_{i,j}  \Delta_{(i,j)}  \leq \sqrt{\gamma.(\sum_{i}  \Delta_{i}^2 + \sum_{j}  \Delta_{j}^2 )}=B$.
Therefore: 
$   C+ Y \leq     Q^{\mathcal{I}}
\leq  C+ Y+B$.
The expectation $\E[Y] =\sum_{i}  p_{i}.\Delta_{i} +\sum_{j} p_{j}.\Delta_{j}$ where $p_i$ (resp. $p_j$) is the probability to take the first choice  of the error $e_i$ (resp. $e_j$) for $Q$.  
Hoeffding's inequality for $Y$, the sum of  the independent $X_i, X_j$ is:
$\Prob(\mid Y - \E[Y] \mid >t) \leq  2.\exp^{-2t^2 / (\sum_{i=1}^{m_1} \Delta_{i}^2+\sum_{i=1}^{m_2 }\Delta_{j}^2)}=\delta$.
Hence :
$$2t^2 / (\sum_{i=1}^{m_1} \Delta_{i}^2+\sum_{i=1}^{m_2 }\Delta_{j}^2)=\ln(2/\delta)~~~~{\rm and }~~~~
t= \sqrt{\frac{1}{2} \cdot (\sum_{i=1}^{m_1} \Delta_{i}^2+\sum_{i=1}^{m_2 }\Delta_{j}^2)) \cdot \ln(2/\delta)}$$

As $Y$ is close to \E[Y] with high probability,  $Q^{\mathcal{I}}$ will be in some interval $[ a,b]$ with high probability.
Let $a= C+ \E[Y] - t$ and $b=C+\E[Y] +  t +B $.  As $C+ Y \leq     Q^{\mathcal{I}}
\leq  C+ Y+B$ and $Y$ is concentrated around $\E[Y]$:
$\Prob[Q^{\mathcal{I}} \notin [ a,b]] \leq \delta  \;\;\;\;~~~~~~~{\rm and } \;\;\;~~~~~~\Prob[ Q^{\mathcal{I}} \in  [ a,b]] > 1-\delta$.
\end{proof}

 As an example, consider the counting query $Q_2$ defined in section \ref{cqd} on the data of section \ref{bd-data}, where the analysis variables belong to two distinct tables.
Recall that  $\Delta_{C2} =2$ and $\Delta_{(C2,A3)}=2$, so  $\gamma=1$ and $B=2$.
  Assume $\delta=0.1$, then $\ln(2/\delta)\simeq 3$ and $t\simeq 2.5$.  
   Hence $C=2, \E[Y]=1$,  $a= C+\E[Y]  - t=0.5$ and $b=C+\E[Y]+  t +B =7.5$. The interval is too large because $B$ which represents the dependency is large.
    
    In case of three or more auxiliary tables, we would similarly have 
 $\Delta_i, \Delta_j, \Delta_k, \Delta_{(i,j)}...\Delta_{(i,j,k)}$. With 
  $L$  auxiliary  tables, 
$\Delta_{(i_1,...i_L)}$ would be the number of tuples $t$ which satisfy a query $Q$ for the correction of the errors 
  $(e_1,...e_L)$. Any $\Delta$ with at least two indices defines a dependency and Hoeffding's type inequality does not handle the dependencies. In the next section, we switch to repairs with dependent probabilities and an approximation technique which handles dependencies.

\section {Statistical constraints in data warehouses}\label{sc-section}

We defined statistical queries and constraints on  data warehouses in section \ref{cqd}. In this section we study the distributions on the repairs and the possible approximation of counting queries on these distributions and not in the worst-case.


\subsection {Distribution   on the repairs and probabilistic partitions}\label{acqnu}

For a statistical constraint $Q^{s}={\mathsf d}_r $,  each repair $R_l$ determines a distribution
${\mathsf d}_l = [Q^{s}]^{R_l} $ and a distance $\dist({\mathsf d}_l,{\mathsf d}_r)$. We choose the probability of the repair with a Gibbs law:
$$q_l= \frac{1}{c}\cdot \exp^{-\dist({\mathsf d}_l,{\mathsf d}_r)}$$
Let $\mu$ be the distribution defined by these probabilities. The constant $c$ is the normalisation factor. We first show in theorem \ref{nu} that the distribution $\mu$ of repairs is non-uniform. We then show that the distribution $\mu$ can be viewed as a probabilistic partition. We can also  reconstruct  the dependent probabilities for some order on the errors using Algorithm \ref{alg}.


\begin{theorem-non} \label{nu}
If  a data warehouse with $m > s/2 $  errors satisfies a statistical constraint $Q^s={\mathsf d}_r $, then the distribution $\mu$ on the repairs is non-uniform.
\end{theorem-non}

\begin{figure}[ht]
\includegraphics[width=80mm]{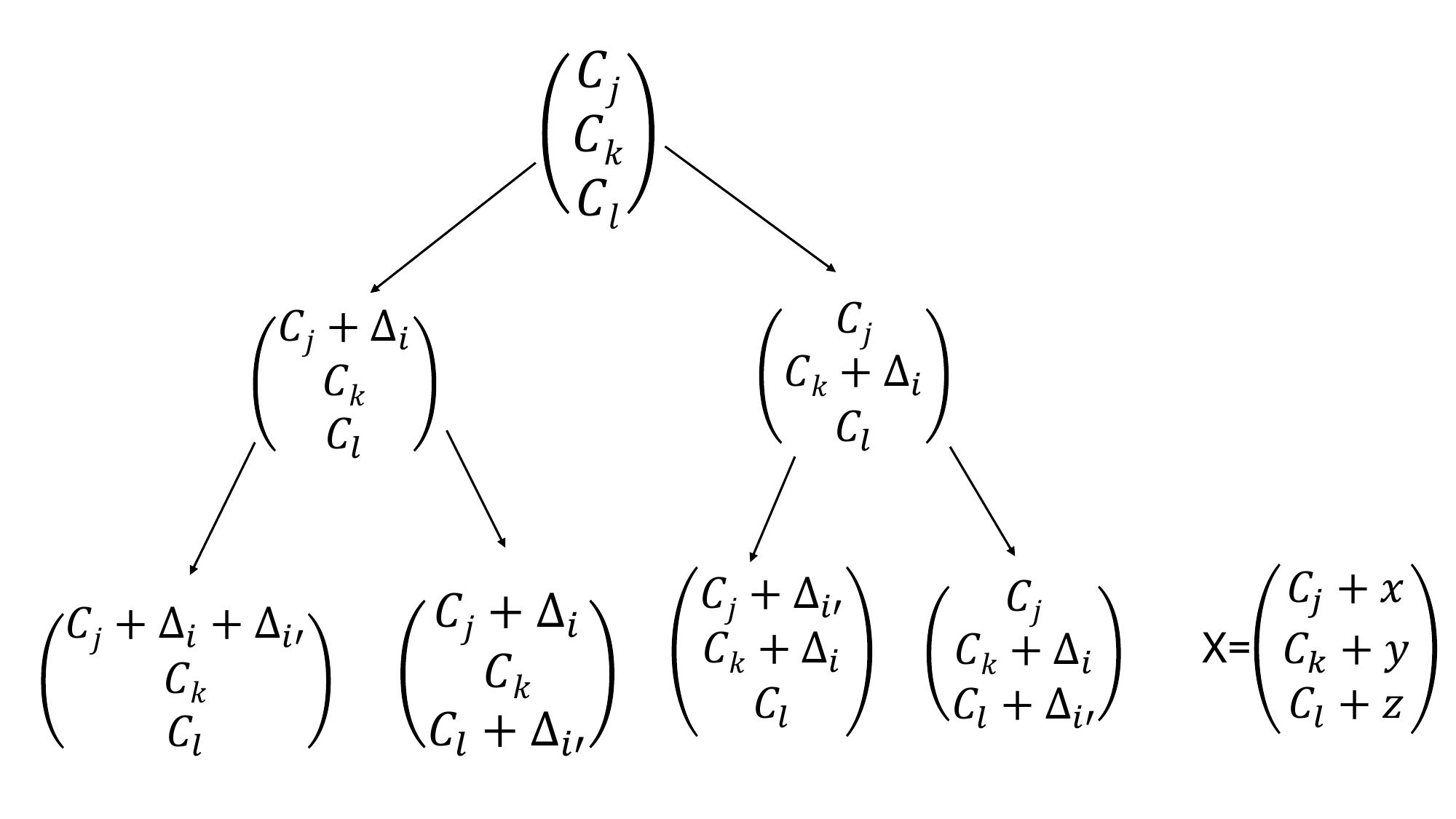}
\caption{Tree of $4$ repairs for  errors $e_i$ and $e_{i'}$: projections on positions $j,k,l$ of the vectors of dimension $s$. Error $e_i$ modifies positions $j,k$ with $\Delta_i$ and error  $e_{i'}$ modifies positions $j,l$ with $\Delta_{i'}$. $X$ is the projection of the reference distribution with total weight $\sum C_i +\Delta_i +\Delta_{i'}$.}
\label{dis}
\end{figure}

\begin{proof}
Let us separate the data warehouse in two parts: the first part $D_1$ with the tuples where the keys are not error-prone for $Q^{s}$ and $D_2$ where at least one key is error-prone for $Q^{s}$. Let us order the errors $e_1....e_m$  by decreasing weights $\Delta_1 \geq \Delta_2 \geq ...\Delta_i \geq ... \Delta_m$. We show that the $L_1$ distances between the results ${\mathsf d}_l$ of 
$Q^{s}$ on each repair $R_l$ and the reference distribution cannot be equal.  Hence the probabilities cannot be uniform.

Let $C$ be the vector of dimension $s$ which is the result of $Q^{s}$ on $D_1$ with absolute values, i.e. $C_i=Q^{s}[i]*\sum_i C_i$.  The $L_1$ distance between two distributions is also equal to the $L_1$ distance between two weighted vectors of the same weight, divided by the sum of the weights.
Each error $e_i$ adds $\Delta_i$ to some component $j$ or to some component $k\neq j$ and produces two partial repairs $R_{i}^1$ and $R_{i}^2$. The results  of $Q^{s}$ with absolute values on $R_{i}^1$ is a vector  $C+
\Delta_i . \delta_j$ and on $R_{i}^2$ a vector $C+
\Delta_i . \delta_k$  where $\delta_j$ is the unit vector of dimension $s$ with $1$ in position $j$ and $0$ elsewhere. We say that the error $e_i$ touches the components $j$ and $k$. Assume without loss of generality that the error $e_{i'}$ touches coordinates $j', l $. 

After $m>s/2$ error corrections we necessarily have a position $1\leq j \leq s$ such that two errors $e_{i}$ and $e_{i'}$ touch the same position $j$, i.e. $j=j'$. Assume $k\neq l$. Consider the values of the component $j$ of $Q^{s}$ on the four  partial repairs
generated by the corrections of the two errors $e_{i}$ and $e_{i'}$: they are $ C_j, C_j+ \Delta_{i}, C_j+ \Delta_{i'}, C_j+ \Delta_{i}+ \Delta_{i'} $, as in Figure \ref{dis}.  The total weight of the four repairs is $\sum C_i + \Delta_{i}+ \Delta_{i'}$.
   
The statistical query $Q^{s}$ on the four partial repairs have the same values on all coordinates except in positions $j,k$ and $l$. 
Let ${\mathsf d}_1$, ${\mathsf d}_2$, ${\mathsf d}_3$ and ${\mathsf d}_4$ the vectors of $Q^{s}$ on the four  repairs
$(R_i^1)_{i'}^1, ...(R_i^2)_{i'}^2$.
Let us prove by contradiction that there is no
weighted vector $X$ of dimension $s$ with the same total weight, such that the distances between $X$ and each ${\mathsf d}_i$ are equal.
Assume the coordinates of $X$ in positions $j,k$ and $l$ are $C_j+x, C_k+y$ and $C_{l}+z$ and $C_i$ for all other $i$, as in Figure \ref{dis}:  $\sum_i X_i=\sum C_i + \Delta_{i}+ \Delta_{i'}$ so that we can just consider the different values in positions $j,k,l$ to compute the distances $\dist({\mathsf d}_i,X)$. 

There are two different approaches. We could  write the three equations which express that 
 $\dist({\mathsf d}_1,X) =\dist({\mathsf d}_2,X)=\dist({\mathsf d}_3,X)=\dist({\mathsf d}_4,X)$, the conservation of the total weight\footnote{      If $x,y,z \geq 0$ we can write:
 $1. ~~~  |x- ( \Delta_{i}+ \Delta_{i'}  )    | +  z   = |x-  \Delta_{i} |  +|z- \Delta_{i'}  |  $, 
 $2. ~~~  |x- ( \Delta_{i}+ \Delta_{i'}  )    | +  y  = |x-  \Delta_{i'} |  +|y- \Delta_{i}  |  $,
  $3. ~~~|x-  \Delta_{i'}     | + z  = | x |  +|z - \Delta_{i'}  |  $,
  $4. ~~~  x+y+z= \Delta_{i}+ \Delta_{i'} $.
 }  and show that there is no solution in $x,y,z$. We use a more direct geometric argument for $L_1$ distances. Let $a=\Delta_{i} \geq b=\Delta_{i'}$. Consider the $3$-dimension space with the origin in $(C_j, C_k, C_l)$ and the points $P_1: (a+b, 0,0)$, $P_2: (a, 0,b)$,$P_3: (b, a,0)$,$P_4: ( 0,a,b)$, corresponding to the four repairs. 
 Consider the triangle  $P_1, P_2, P_3$ and its center $X^*$ for the $L_1$ distance.  
 
 The intersection of the bisections between $P_1, P_2$, the bisection between $P_2, P_3$, and the plane 
$x+y+z= a+b $ is $X^*$. 
 There are two cases for the position of $X^*$. We then show  that $\dist({\mathsf d}_4,X)$ is always greater than the  three other distances. 
 
 $\bullet$ Case 1, $\frac{1}{2} \le \frac{a}{b} \le 2$. Then:
$$X^* = \left(\frac{2a+2b}{3},\; \frac{2a-b}{3},\; \frac{2b-a}{3}\right)$$
The distance of $X^*$  to $P_1, P_2, P_3$ is $\frac{2(a+b)}{3}$. The distance of $X^*$  to $P_4$ is twice, 
$\frac{4(a+b)}{3}$.

 $\bullet$ Case 2,$a > 2b$. Then 
$$X^* = \left(\frac{a}{2} + b,\; \frac{a}{2},\; 0\right)$$
The distance of $X^*$  to $P_1, P_2, P_3$ is  $a$. The distance of $X^*$  to $P_4$ is greater,
$a+2b$.
 A similar analysis can be made if $k =l$ in two dimensions $(j,k)$. The four points are aligned on the line $x+y=a+b$ and cannot have a center.
 We conclude that the distances between a reference distribution 
$X$ and each ${\mathsf d}_i$ cannot be equal. Therefore the distribution on the repairs is non-uniform.
\end{proof}

If  $m < s/2 $, it is possible that all the errors touch distinct positions.  Each $\Delta_i$ touches positions $j$ and $k$. In this case, let $X$ the vector which takes the average of each component, i.e. 
$C_j +\Delta_i/2$ and $C_k +\Delta_i/2$. It guarantees equal distances to all the repairs  and a uniform distribution on the repairs. It is a singularity, as a random point $X$ will give different distances with high probability.

For the example in Appendix \ref{1dim} the statistical constraint is $Q_1^s={\mathsf d}_r$, the vector $C=(2,1,0)$ and $\Delta_{C2}=4$. Among the three errors on the Schema of table  \ref{solap}, only  $C2$ is an error for  $Q_1^s$. The distribution on the two repairs is $(0.53, 0.47)$, see Appendix \ref{1dim}, i.e. non-uniform although $m<s/2$. A similar situation occurs in Appendix \ref{2dim} where the statistical constraint is $Q_2^s={\mathsf d}_2$.\\


{\bf Probabilistic partitions}. We can represent each repair $R_i$ as a partition of the data warehouse. A repair selects some tuples and therefore eliminate others. It is a direct application of the probabilistic partition model defined in \ref{ppam}, which proposes a probabilistic version of  the classical partition model \cite{S87}.  For the statistical query $Q_1^s={\mathsf d}_r$, the repair $R_1$ can be represented by the partition $\{f_1,f_2, f_4, f_5\}$    of  the {\em Customer} relation of table  \ref{solap}. The repair $R_2$ can be represented by the partition $\{f_1,f_3, f_4, f_5\}$. 

For the four repairs  of Appendix \ref{2dim}, we need partitions of both the {\em Customer} and the {\em Account} relations, as defined in Appendix \ref{ppdt}.
 To each partition, there is a probability and the model generalizes  the classical probabilistic relations where each tuple has an independent probabiity. The  dependencies can be made explicit if we reconstruct the elementary probabilities for each error.  \\

{\bf Reconstruction of the elementary probabilities}. Given a distribution $\mu$ on the repairs $R_i$ and an order $\sigma$ on the errors, consider the general algorithm to reconstruct the  elementary probabilities of each error. Let $e_1, e_2...e_m$ the sequence of errors defined by $\sigma$.
 The reconstruction algorithm \ref{alg} first constructs  the probability $p_1(e_1=1)$ that the first error $e_1$ selects the first correction and  the probability $p_1(e_1=2)$ that the first error $e_1$ selects the second correction,  the complement probability. On each branch, it inductively computes the elementary conditional probabilities $p_i(e_i=c_i \mid  e_1=c_1, ...e_{i-1}=c_{i-1})$ for each error $e_i$ where $c_i  \in \{1,2\}$ is the choice of the correction. We assume the corrections are binary and write $R_j ^i=1$  if the $i$-th error takes the first correction in $R_j$ and 
 $R_j ^i=2$  if the $i$-th error takes the second correction in $R_j$.  
\begin{algorithm}[h]
{\bf Algorithm RC$(\mu,m)$}\\
 $p_1(e_1=1)= \sum_{R_j ^1=1} \mu(R_j);   \hspace{2cm}    p_1(e_1=2)= 1-p_1(e_1=1)$\;

 \For{each $i=2,\ldots  m $ :}
{
\For{each $c_1,\ldots  c_{i-1}$ :}
{
$p_i(e_i=1 \mid  e_1=c_1, ...e_{i-1}=c_{i-1})= \sum_{R_j ^1=c_1, ...R_j ^{i-1}=c_{i-1},R_j ^i=1} \mu(R_j)$\;

$p_i(e_i=2 \mid  e_1=c_1, ...e_{i-1}=c_{i-1})= 1-p_i(e_i=1 \mid  e_1=c_1, ...e_{i-1})$\;
}
}
output $\{ p_i (e_i=c_i \mid  e_1=c_1, ...e_{i-1}=c_{i-1}) :  i=1,..m \}$

 \caption{Reconstruction of the $p_i$ given a distribution $\mu$ on the repairs and an order $\sigma$}\label{alg}
\end{algorithm}

The probabilities are dependent on the history. In general:
$$ p_2 (e_2=c_2 \mid  e_1=c_1=1)\neq p_2 (e_2=c_2 \mid  e_1=c'_1=2)$$
In Appendix  \ref{1dim} and \ref{2dim}, we give the explicit probabilistic space of the statistical constraints, of dimension $1$ and $2$.  The dependencies of the errors are captured by the distribution $\mu$ and to compute relative to $\mu$ integrates the dependencies.

\subsection {Approximate Consistent Query Answering in expectation}\label{acqbd}

In this section, we study the case when the $\Delta_i, \Delta_j, \Delta_{i, j}$ associated to a statistical query $Q$, are ordered by decreasing values. We  define the $\PLW$, the {\em Power Law of the Weights} and first analyze the approximation of CQA in expectation. We then consider a weaker hypothesis $\LDW$.

Let $f$ a power function such that:
$f(i)=c/i^{\alpha}~~~~{\rm where}~~\alpha > 1~~~~{\rm and }~~c ~~{\rm is ~~ a ~~ constant }$. Assume that $g(i)~~{\rm is ~~the }~~ i {\rm -th ~~largest}~~\Delta_j$.

\begin{definition}
The  weights $\Delta_i, \Delta_j, \Delta_{i, j}$ associated to a statistical query $Q^s$, follow a
$\PLW$, if there exists a power function $f$ and some integer $k$ such that:
$$\forall i>k ~~~~g(i) \leq f(i)$$
\end{definition}

This notion is appropriate when the weights $\Delta_i$ are continuous values such as {\em DURATION}. In the case of discrete values such as the number of tuples, the $\PLW$ forces all small values to be $0$.
This statistical law generalizes the classical Power Law degree distribution of graphs. Consider the bipartite graph $G$ with two distinct domains $U$ and $V$: the domain $U$ is the the set of error prone keys $k_i, k_j, (k_i,k_j)$ associated with a statistical query $Q^s$, the domain $V$ is the set of tuples of the data warehouse. There is an edge between a node $u\in U$ and a tuple $t\in V$ of the data warehouse if the error-prone keys $u$ all appear in $t$. The degrees of the graph $G$ restricted to $U$ are the $\Delta_i, \Delta_j, \Delta_{i, j}$ and $\PLW$ states that $G$ follows a Power Law degree distribution.

\begin{figure}[ht]
\includegraphics[width=100mm]{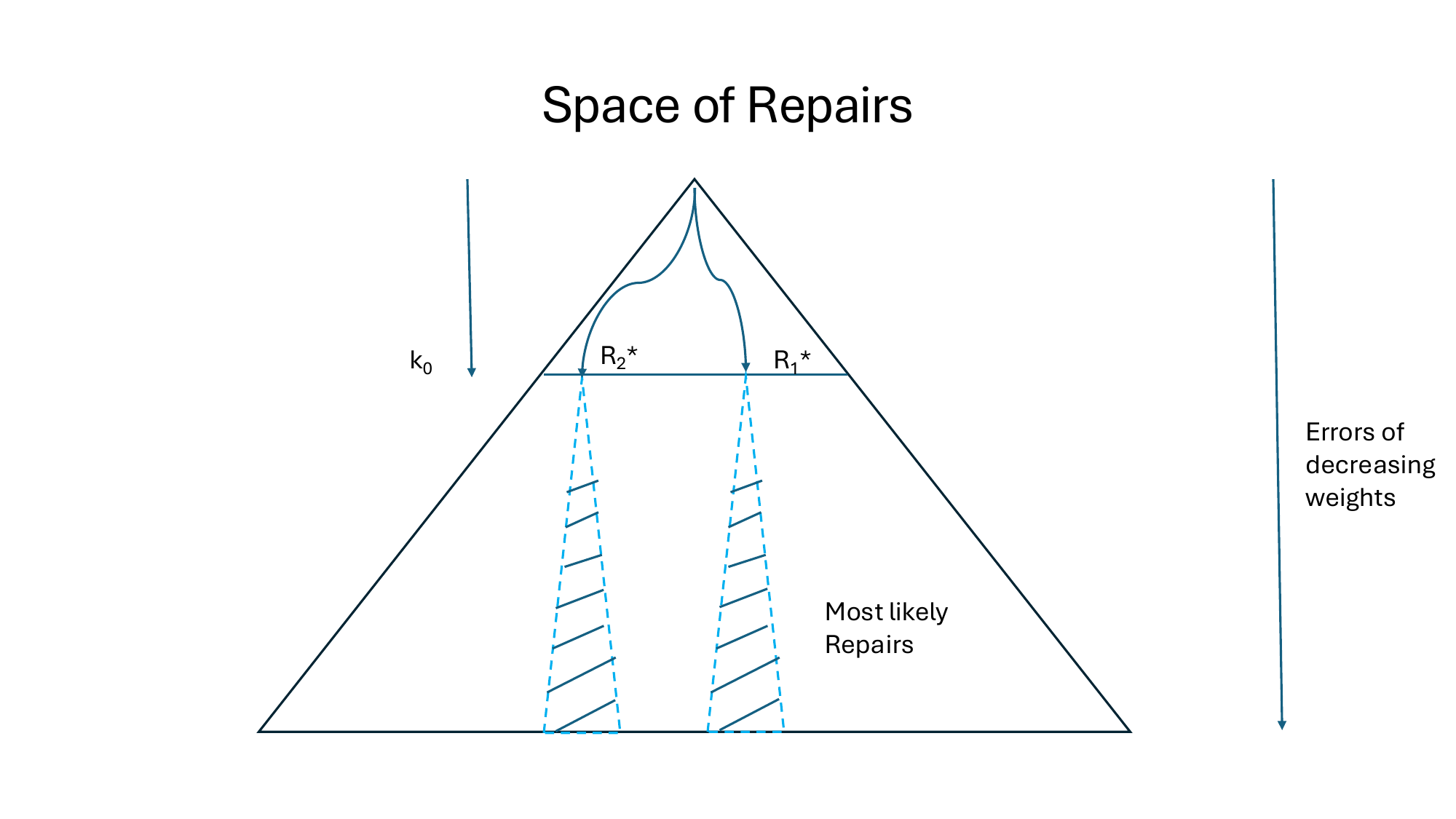}
\caption{Correction tree: errors are ordered by decreasing $\Delta_i$, each layer defines a distribution on  partial repairs. At depth $k_0$, let $R_1^*$ be the repair with the highest probability, $R_2^*$ the repair with second highest,...$R_p^*$ the repair with the $p$-highest probability.}
\label{disr}
\end{figure}

The
{\em Correction tree},  see figure \ref{disr}, describes at each layer the partial repairs for the correction of errors ordered by the decreasing order on the $\Delta_i$ for a statistical query $Q^s $. It  defines a distribution on the partial repairs, based on the distance between $Q^s$ and  the reference distribution. Assuming a $\PLW$, we show in Lemma \ref{pl} that there exists a level $k_0$ such that the weights $\Delta_i $ become small below $k_0$. 
We first quantify how  a finite $k_0$ implies  small $\Delta_i $ below $k_0$. Without loss of generality assume $\alpha=2$.
\begin{lemma}\label{pl}
Assume the $\Delta_i$ follow a power law where $\alpha=2$. Then:

$ \forall \delta ~~\exists k_0,c' ~  \sum_{i \leq k_0} \Delta_i /\sum_{i } \Delta_i  \geq 1-\delta$ and $ \sum_{i > k_0} \Delta_i  \leq c'.\delta$.
\end{lemma}

\begin{proof}
The serie $\sum 1/i^2$  converges to $c=\pi^2/6 \simeq 0.6$. We can bound the tail of the distribution $ \sum_{i > k_0} \Delta_i $ by $1/k_0$. Therefore: 
$$ \frac{  \sum_{i \leq k_0} \Delta_i }{\sum_{i } \Delta_i}  \geq  1- \frac{6}{\pi^2. k_0}=1-\delta$$
 Hence $k_0=\frac{6}{\pi^2. \delta}$. Each $\Delta_i$ below $k_0$ is less then $2.8.c \delta^2$  and
 $\sum_{i \leq k_0} \Delta_i \leq 1.7.c \delta=c'.\delta$.
\end{proof}

In the general case where  $\alpha > 1$, the serie $\sum 1/i^{\alpha}$ is Riemann's zeta value $S=\zeta(\alpha)$. Let $c=1/S$,  the tail of the serie $\sum 1/i^{\alpha} \leq 1/(S.(\alpha-1).k_0^{\alpha-1}$ so we get similar bounds with $k_0^{\alpha-1}$ replacing $k_0$.

Let $R_1^*$ the partial repair at depth $k_0$ whose  distance to the reference distribution is the smallest.
The probability of the partial repairs at level $k_0$ is non-uniform by theorem \ref{nu}, hence greater than $2^{-k_0}$. All the repairs below $R_1^*$ in the Correction tree will also be close  to the reference distribution, because the $\Delta_i$ below $k_0$ are small.   Let $R_2^*$ be the partial repair whose distance  to the reference distribution is the second smallest and  $R_j^*$ the partial repair whose distance is the $j$-th smallest.

Suppose  the statistical constraint concerns a statistical query $Q^s $ which involves all the analysis variables of the schema. A counting query $Q' $ is some projection of $Q^s$ and the errors for $Q'$ are included in the errors for $Q^s$. We can then approximate $Q'$  by just looking at the most likely partial repairs $R_1^*,R_2^*,....R_p^*$. The total repairs at depth $m$ below some $R_j^*$ have a probability close to the probability of $R_j^*$ because the distance to the reference distribution is close to the distance of $R_j^*$. The result of $Q'$ will then be close to  $a_1$, the value of $Q'$ on $R_1^*$ or close  to $a_2$, the value of $Q'$ on $R_2^*$ or .....close to  $a_p$, the value of $Q'$ on $R_p^*$ with high probability, because the $\Delta_i$ below $k_0$ are small.

\begin{theorem-non} \label{ske}
Let a data warehouse on a schema ${\mathcal S}$ which satisfies a statistical constraint on all the analysis variables of the schema,  with  $m$   key errors  and such that the $\Delta_{i}$ for the statistical query $Q^s$ follow a $\PLW$.
 For a counting query $Q'$ on the OLAP schema ${\mathcal S}$,   for all $\eta, \delta$, there exist values $a_1,...a_p$ and a constant $c'$ such that $\Prob_{\mu}[ Q' \in [ a_1,a_1+c'.\delta]~~\vee  [ a_2,a_2+c'.\delta]~... [ a_p,a_p+c'.\delta]~] > 1-\eta$. 
 The time complexity is independent of $m$.

\end{theorem-non}

\begin{proof}

By lemma \ref{pl},$ \exists k_0    \sum_{i < k_0} \Delta_i /\sum_{i } \Delta_i  \geq 1-\delta$.
We can define the partial repairs at depth $k_0$: if an error $e_i$ is before $k_0$ in the enumeration by decreasing values of $\Delta_i$, the Correction tree considers the two possible corrections on each branch. If an error $e_{i,j}$ is before  $k_0$ the Correction tree considers the possible branching for the $i,j$ not yet seen.
By theorem \ref{nu}, the distribution of partial repairs at depth $k_0$ is non-uniform.

Let $R_1^*$ the partial repair after the correction of the first $k_0$ errors whose distance $\dist_1$ between the statistical query and the reference distribution is minimum, hence the probability is maximum.  The 
 $\Delta_i $ below $k_0$ are small (less than $c'.\delta^2$) because of the $\PLW$, so the distance between
 the statistical query on the repairs at depth $m$ below $R_1^*$ and the reference distribution is in the interval  $\dist_1\pm c'.\delta/M$ where $M>1$ is the total absolute value, as the  $\sum_{i \geq k_0} \Delta_i <c'.\delta$. The distance is also in the interval $\dist_1\pm c'.\delta$ and the  probability is:
 $$c.e^{- \dist_1 \pm c'.\delta}=c.e^{- \dist_1}.e^{ \pm c'.\delta} \simeq c.e^{ -\dist_1}.(1\pm 2c'.\delta)$$
 
Therefore the probability of all the repairs at depth $m$ below $R_1^*$ is close to $2^{-k_0}(1\pm2c'\delta)$ and greater than $2^{-k_0}(1-2c'\delta)$.
$Q'$ is a projection of $Q$. Therefore the errors for $Q'$ are also errors for $Q$ and the Correction tree for $Q'$ is the Correction tree for $Q$ where we remove the errors for $Q$ which are not errors for $Q'$. Let $a_1$ be the result of $Q'$ on the partial repair $R_1^*$. If we correct the errors below $R_1^*$, the impact is at most $ \sum_{i > k_0} \Delta_i  \leq c'.\delta$. We can therefore write:
$\Prob_{\mu}[ Q' \in [ a_1,a_1+c'.\delta]~~] > 2^{-k_0}(1-2c'\delta)$. If $2^{-k_0}(1-2c'\delta) < 1- \eta$, find the second most probable $R_2^*$ and a similar constant $a_2$  such that:
$\Prob_{\mu}[ Q' \in [ a_2,a_2+c'.\delta]~~] >\Prob_{\mu}[R_2^*] (1-2c'\delta)$. Therefore:
$$\Prob_{\mu}[ Q' \in [ a_1,a_1+c'.\delta]~~\vee  [ a_2,a_2+c'.\delta]] >  (2^{-k_0}+\Prob_{\mu}[R_2^*] ).(1-2c'\delta)$$
We consider $R_3^*...R_p^*$ and $a_3...a_p$ until the total mass is greater than $1-\eta$ and $p\leq 2^{k_0}$. As $k_0$ is independent of $m$, the total time complexity is independent of $m$.
\end{proof}

 For the OLAP Schema ${\mathcal S}$ in figure \ref{solap}, let $Q^s(sb,city, country)$ be the global distribution of the schema. To simplify,  we ignore the variable {\em country} and consider $Q^s_2(sb,city)$ and the reference distibution  $\mathsf{d_2}$ and the statistical constraint is 
$Q^s_2=\mathsf{d_2}$, given in Appendix \ref{2dim}. As an example, assume $Q'$ is $Q_1$ the number of visits for customers in L.V.  We have $4$ repairs and the result of $Q'$ is $[6, 6+c'.\delta]$ or $[2,2+c'.\delta]$. In this case, $\delta=0$ as we have only two errors. 
In the exact worst-case setting in Appendix \ref{maxsat}, the answer to $Q_1$ is the interval $[2,6]$.\\
 
  $\PLW$ is a very  strong hypothesis, especially in the case of the {\em Count } operator.  Weaker laws such as the  {\em Law of Decreasing Weights} with parameter $\eps$, $\LDW(\eps)$,  can be considered. In this case, we require that:  $\exists k_0 ~~~\sum_{i > k_0} \Delta_i <  \eps. \sum_{i } \Delta_i =\eps_0$. In order to maintain $\eps_0$  small, one can imagine $k_0 = O(\log m)$ or $O(poly(\log m))$  for a given $\eps$. The bounds we obtain are not as good as in the $\PLW$ case, but the approach is similar.

\begin{theorem-non} \label{ske1}
Let a data warehouse on a schema ${\mathcal S}$ which satisfies a statistical constraint on all the analysis variables,  with  $m$   key errors  and such that the $\Delta_{i}$ for the statistical query $Q^s$ follow a
 $\LDW(\eps)$.
 For a counting query $Q'$ on the OLAP schema ${\mathcal S}$,   there exist values $a_1,...a_p$ such that $\Prob_{\mu}[ Q' \in [ a_1,a_1+\eps_0]~~\vee  [ a_2,a_2+\eps_0]~... [ a_p,a_p+\eps_0]~] > 1-2\eps$.

\end{theorem-non}

\begin{proof}
Let $k_0$ defined by the $\LDW(\eps)$ law.
As in theorem \ref{ske}, let $R_1^*$ the partial repair after the correction of the first $k_0$ errors whose distance $\dist_1$ between the statistical query and the reference distribution is minimum, hence the probability is maximum.  The 
 $\Delta_i $ below $k_0$ are  less than $ \eps_0$ because of the $\LDW$, so the distance between
 the statistical query on the repairs at depth $m$ below $R_1^*$ and the reference distribution is in the interval  $\dist_1\pm \sum_{i > k_0}  \Delta_i/ \sum_i \Delta_i$. Because of the $\LDW$, the
 distance is in the interval $\dist_1\pm  2\eps$  and the probabilities  are also high.
 
 The errors for $Q'$ are also errors for $Q$ and the Correction tree for $Q'$ is a simplified Correction tree  where we remove the errors for $Q$ which are not errors for $Q'$.
 We then consider $a_1$ the result  of $Q'$ on $R_1^*$ and the interval is $[ a_1,a_1+\eps_0]$. We repeat the construction with $R_2^*$ and obtain 
  $a_2$. .... until $a_p$ such that the total mass is close to $1-2\eps$. Therefore: 
 $\Prob_{\mu}[ Q' \in [ a_1,a_1+\eps_0]~~\vee  [ a_2,a_2+\eps_0]~... [ a_p,a_p+\eps_0]~] > 1-2\eps$.
\end{proof}

Both these results produce an approximation following definition \ref{acq} for an additive error. We have a deterministic algorithm which produces  the values $a_1, a_2,....a_p$. The integer $p$ is determined by the concentration of the distribution $\mu$, following the analysis of Theorem \ref{nu}. If it is very concentrated then $k_0$ is small and so is $p \leq 2^{k_0}$. For the  $\LDW$, we expect a much larger $p$. The width of the intervals is determined by the relative weight below $k_0$ compare to the total weight.
The dependencies of the different errors explain why the problem is hard in the worst-case. They determine the distribution $\mu$ and  we  only approximate the counting queries relative to $\mu$, using definition \ref{acq}.\\

{\bf Applications}. At any level of the correction tree, there is a tradeoff between the concentration of the distribution $\mu$ at depth $k_0$ and the weigths $\Delta_i$ for $i \geq k_0$.  In the ideal case, there is a concentrated distribution $\mu$ and small weights below $k_0$. If  the concentration is weak and the  $\Delta_i$ are uniform, the approximation becomes very weak. 

In order to identify the most likely repairs $R_1^*$, $R_2^*$,...$R_p^*$ at depth $k_0$ which capture a probability $1-\delta$ at depth $k_0$, we follow a greedy approach. We  order  the errors by decreasing weights $\Delta_i$.  We compute the distances at each stage between  $[Q] ^{R_i}$ and the reference distribution: if the distance is too large, we prune the tree. In general, we will not explore all the $2^{k_0}$ repairs at depth $k_0$. We will never explore the $2^m$ repairs,  but only $R_1^*$, $R_2^*$,...$R_p^*$.
For a  counting query $Q'$, the projection of the global statistical query $Q^s$, we evaluate $Q'$ on  $R_1^*$, $R_2^*$,...$R_p^*$  to obtain 
$a_1,...a_p$. We then estimate the total weight $\sum_{i \geq k_0} \Delta_i$ for $Q'$ for the $\eps$ error around each of the $a_i$.

  \section{Conclusion}

We propose a framework to study non worst-case approximations in the context of counting queries in data warehouses with key errors. We first investigated the case of no statistical constraint in section \ref{acq}. For one auxiliary table we can approximate counting queries using Hoeffding's inequality because the  errors are independent. For two tables, some of the random variables become dependent and the approximation is weaker. It shows the limitations of the worst-case approximations.

We then show that with statistical constraints  the probabilistic distribution $\mu$ of repairs is non-uniform. With an additional hypothesis, the {\em   Power Law of the Weights} $\PLW$ hypothesis or the weaker {\em  Law of Decreasing Weights}  $\LDW$, we  can approximate counting queries in expectation on $\mu$.

\bibstyle{plain}
\bibliographystyle{plain}
\bibliography{../../x1}

\appendix

 \section {Worst-case approaches}  \label{sa}
 For a counting query $Q$, we may want to find the smallest interval which includes the values of all the possible repairs or an interval which includes values with high probability.
 
 \subsection {$\MaxSAT$ approach  \cite{DK21a,DK22}} \label{maxsat}
 
Given a search query $Q$ on a relational database with key errors, 
\cite{DK19} define  a reduction to $\MaxSAT$ in order to compute an interval $[a,b]$ such that $a$ is the minimum value of $Q$ and $b$ is the maximum value of $Q$ on the set of repairs. It was  extended in \cite{DK21a,DK22} to counting queries.

Two tuples of a relation $R$ of an instance $I$ are key-equal if they agree on the key attributes of $R$.
A   sub-instance $W$ of $I$ is a {\em minimal witness to a conjunctive boolean query $Q$ on $I$} if $W \models Q$ and for every proper subset $W'$ of $W$, $W' \not\models Q$.
 \cite{DK19} constructs a CNF formula $\phi$ with  boolean variables $x_i$ ($i=1,\dots ,n$) for each tuple $f_i$ of $I$ such that 
there exists a satisfying assigment of $\phi$  if and only if there exists a repair such that $Q$ is false. It generalizes to non boolean queries with additional variables.

The range of consistent answers to $Q$ on $I$ consists in  the interval $\lbrack glb(Q,I), lub(Q,I) \rbrack$ whose endpoints are the greatest lower bound and the least upper bound of the possible answers to $Q$ on $I$. In \cite{DK21a,DK22} the authors propose   a  reduction to variants of the $\MaxSAT$ problem to give the range of counting queries defined by SQL expressions:  the Weighted Partial $\MaxSAT$ problem and the dual problem $\MinSAT$ for minimization. The formula $\phi$ which is associated to the query is composed with two types of clauses: the $\alpha$ clauses which have to be absolutely satisfied and the $\beta$ clauses with a positive weight. The goal is to find an assignment that satisfies all the $\alpha$ clauses and maximizes (respectively minimizes) the sum of the weights of the satisfied  $\beta$ clauses.

The $\alpha$ clauses are constructed in such a way that there is a one-to-one correspondence between the assignments satisfying the conjunction of the $\alpha$ clauses and the repairs of the instance $I$. Let $G_j$ be a group of tuples with the same key value.

\begin{itemize}
\item for each $G_j$, $\alpha_j$ is the clause $\bigvee_{f_i \in G_j} x_i$,
\item for each $G_j $, for each pair of facts $(f_m,f_n)$ in $G_j$ such that $m\neq n$,  $\alpha_j^{mn}$ is the clause $(\neg x_m \vee \neg x_n)$
\end{itemize}
Let $\mathcal{W} $ the set of witnesses to an answer, i.e. the potential tuples of the data warehouse which may satisfy $T$. For each witness $W_j \in \mathcal{W} $, we consider the clause:

~~~~~~~~~~$\bullet$  $\beta_j = ( \vee_{f_i \in W_j} \neg x_i , m_j)$ where $f_i \in W_j$ are the tuples of the witness $W_j$ and $m_j$ is the weight of the clause. 

Each $\beta$ clause expressed the absence of a witness to the query $T$ and has a weight of $1$ for the case of an operator of type $Count$. The formula $\phi$ is the conjunction of the $\alpha$ and $\beta$ clauses. An example is given below.

\begin{proposition}
Let  $J$ be  a repair of an instance $I$, corresponding to an assignment $s$ satisfying the formula $\phi$ and let $sw(\phi ,s)$ be the {\em sum of the weights of the $\beta$ clauses of $\phi$ satisfied by $s$}. Since $\mathcal{W} $ is the set of witnesses to $q$ and $Q(J)$ is the answer on the repair $J$: 
\begin{align}
 ~~~~~~~~
sw(\phi ,s) = \mid \mathcal{W} \mid - ~Q(J)
 \label{sw}
 \end{align}
 where $\mid \mathcal{W} \mid $ is the total weight of the witnesses.
 
 \end{proposition}
 Thus the answer $Q(J)$ is minimized when $s$ is a maximum satisfying assignment to $\phi$, a solution to $\MaxSAT$. A similar argument can be used to prove that $Q(J)$ is maximized when $s'$ is a minimum satisfying assignment, a solution of $\MinSAT$.

Consider the counting queries $Q_1$ and $Q_2$ from section \ref{cqd}.
Following the reduction defined in the preceding section, we construct the $\alpha$ clauses: \\
$x_1,  (x_2\vee x_3), x_4, x_5, x_6, x_7, (x_8 \vee x_9), x_{10}$ \\
$(\neg x_2\vee \neg x_3), (\neg x_8 \vee \neg x_9)$ \\
Consider the witnesses for $Q_1$: $f_{16}, f_{17}, f_{18}, f_{19}, f_{20}, f_{21}$ and the corresponding $\beta$ clauses:
$$(\neg x_2,1),  (\neg x_2,1), (\neg x_4,1), (\neg x_2,1), (\neg x_2,1),(\neg x_4,1)$$
A maximum satisfying assignment ($x_2=0$) falsifies two $\beta$ clauses $(\neg x_4,1)$ hence $sw(\beta ,s)=4$ and a minimum satisfying assignment ($x_2=1$) falsifies six $\beta$ clauses hence $sw(\beta ,s')=0$ .
$|\mathcal{W} |=6$. The interval is $[2,6]$ by the rule (\ref{sw}).\\

Consider the witnesses  for $Q_2$: $f_{18}, f_{19}, f_{20}, f_{21}$ and the corresponding $\beta$ clauses:
$$(\neg x_4 \vee \neg x_{10},1), (\neg x_4 \vee \neg x_{7},1), (\neg x_2 \vee \neg x_{9},1), (\neg x_2 \vee \neg x_{9},1)$$
A maximal satisfying assigment ($x_2=0$ ou $x_9=0$) falsifies two clauses, hence $sw(\beta ,s)=2$ ($2$ satisfied clauses). 
A minimal satisfying assigment falsifies the four $\beta$ clauses, hence $sw(\beta ,s')=0$. 
$|\mathcal{W} |=4$ so the interval is $[2,4]$ by the rule (\ref{sw}), or $Q^{\mathcal{I}}=|\mathcal{W} | - sw(\beta ,s)$.

\subsection {Approximate  case}

 We generalize  the Hoeffding's approach when the correction process is non Bernouilli, i.e. there are more than $2$ possible choices and when the aggregation operator is the Sum.
 
If the error $e_i$  has $k$ choices, we take each choice $j$ with probability $p_{i,j}=1/k$  and the weight is 
$\Delta_{i}^j \in \{0,\Delta_{i}\}$.
The expectation of   $Q^{\mathcal{I}}$  in theorem \ref{app} is:
$$\E[ Q^{\mathcal{I}}]= C+ \sum_{i=1}^m \sum_{j} ~  (p_{i,j}\cdot \Delta_{i}^j)$$
and we find similarly $a$ and $b$ such that 
$\Prob[ Q^{\mathcal{I}} \in  [ a,b]] > 1-\delta$.

Consider now the aggregation operator $\sum$ instead of $count$. We generalize Theorem \ref{app}:

\begin{cor} \label{appcor1}
If the correction process is  Bernouilli and $Q$ is an aggregation  query on a data warehouse, using the operator Sum on the variable $A$, and errors are in an auxiliary single table, then there exist $a, b$ such that  $ \E[ Q^{\mathcal{I}}] = (a+b)/2$ and
$\Prob[ Q^{\mathcal{I}} \in [ a,b]~~] > 1-\delta$.
\end{cor}

\begin{proof}
Let $A$ be the measure attribute of the counting query $Q$ and let $C_{i}$ be the set of tuples $t$ of the data warehouse added by the correction of the error $e_i$ which satisfies the selection of $Q$.
Let  $\Delta_i=\sum_{t \in C_{i}} t.A$.
The expectation of   $Q^{\mathcal{I}}$ is:
$$\E[ Q^{\mathcal{I}}]= C+ \sum_{i=1}^m (p_i.\Delta_i)$$
The argument is then similar to the one in  theorem \ref{app}.
\end{proof}

With several tables, we get dependencies such as $\Delta_{i,j}$ and the approximation does not scale. 

\subsection {Hardness results for two auxiliary  tables}\label{sth}

In the case of queries whose result depends on the errors in several tables, as the $Q_2$ query,  consider the following problem: we fix an interval and ask for the probability that the result of $Q_2$ is in the interval. In the case of two auxiliary tables, the $\beta$ clauses introduced in section \ref{maxsat} are  an instance of
$\mathsf{Monotone-2SAT}$. The counting problem for  monotone  $\MSAT$ is $\#P$ hard, as shown by 
\cite{V79} and hard to approximate.  We then show that it is hard to approximate the interval of a counting query in this setting.

Let $X$ be a $SAT$ intance with $m$ clauses and $n$ variables, and $c$ an integer less than $m$. Let  $nsat(X,c)=|\{ \sigma: ~~ \sigma \models_c x \}|$ be the number of valuations $
\sigma$ which satisfy exactly $c$ clauses of $X$.

The  function $nsat(X,c)$ is $\#P$-hard because one can reduce
 $\#sat(X)=|\{ \sigma: ~~ \sigma \models  X \}|$, the classical $\#P$-hard counting function to $nsat(X,c)$
 by the simple reduction
xhere $c=m$, as  $\#sat(X)=nsat(X,m)$.

We can assume that the monotone clauses are of the form:
$$ \neg x_i \vee \neg y_j$$ 
with  two distinct sets of variables $\{x_i\}$ and  $\{y_j\}$. This problem is also $\#P-hard$, as  $\#sat(X)$ counts the number of independent sets in a bipartite graph  where the nodes are the $\{x_i\}$ and  $\{y_j\}$ and there is an edge $(x_i,y_j)$ iff $ \neg x_i \vee \neg y_j$ is a clause of $X$. This counting problem $\#BIS$ is also shown $\#P-hard$
in  \cite{V01}.
We can then reduce $nsat(X,c)$ to a database  problem with an  instance $I$ and a counting query $Q$ such that  $nsat(X,c)$ is directly related to
$\Prob[ Q^{\mathcal{I}} =c]$.

\begin{theorem-non} \label{non-approx}
There is a counting query  $Q$ on a data warehouse, using the Count operator, a constant $c$ and errors in two parallel tables such that  if the distribution of repairs is uniform then it is $\#P$-hard to compute
$\Prob[ Q^{\mathcal{I}} =c]$.
\end{theorem-non}

\begin{proof}
Let us reduce $nsat(X,c)$ to the database problem where on an instance $I,c$, we compute 
$\Prob[ Q^{\mathcal{I}}=c] $.The instance $I$ is defined by $3$ relations  {\em Customer(CID,CITY)}, {\em Account(ACCID,TYPE)} and {\em Visits(CID,ACCID)}, with CID and ACCID as primary keys. The query  $Q$ counts the number of  {\em Visits} for customers who live in {\em  L.V. } (Las-Vegas) and have a {\em Checking} Account.  

Given a monotone  2SAT instance with clauses of the type $\neg x_i \vee \neg y_j$ or equivalently an instance of a bipartite graph, we construct  a Database instance $I$. For each clause $\neg x_i \vee \neg y_j$ we first generate
the following 
$3$ tuples:

$\bullet$ a tuple $(C_i, A_j)$ in the table {\em Visits(CID,ACCID)},

$\bullet$ a tuple $(C_i, L.V.)$ in the relation {\em Customer(CID,CITY)}, 

$\bullet$ a tuple of the form $(A_j, ~Checking)$ in the relation 
{\em Account(ACCID,TYPE)}, 

The second and third tuples are the witnesses of the first tuple of the table {\em Visits}. 
We then generate key-errors for each $C_i$ and each $A_j$, namely:

$\bullet$ a tuple $(C_i, L.A.)$ in the relation {\em Customer(CID,CITY)}, 

$\bullet$ a tuple of the form $~(A_j, ~Saving)$ in the relation 
{\em Account(ACCID,TYPE)}, 

For each key-error  in the tables   {\em Customer(CID,CITY)} and {\em Account(ACCID,TYPE)} there are exactly two choices of correction. Each repair selects one of the two choices with probability $1/2$, hence the probabilistic space over the $n$ variables   $\{x_i\}$ and  $\{y_j\}$ is uniform.  For each $1\leq c \leq m$, we have:
$ nsat(X,c)= \Prob[ Q^{\mathcal{I}}=c]\cdot 2^n$.

\end{proof}
\begin{cor} 
Given  $a, b$ and a counting query $Q$, it is $\#P$-hard to compute 
$\Prob[ Q^{\mathcal{I}} \in [ a,b]~~] $.
\end{cor}

\begin{proof}
We can reduce the database problem where on an instance $I,c$, we compute 
$\Prob[ Q^{\mathcal{I}}=c] $ to the problem where on instance   $Q,a,b$ we compute
$\Prob[ Q^{\mathcal{I}} \in [ a,b]~~] $.
We just set  $a=b=c$ and $\Prob[ Q^{\mathcal{I}} =c]=Prob[ Q^{\mathcal{I}} \in [ a,b]~~] $.
\end{proof}

The search problem, computing the probability that $Q$ is in some interval is $P$ for one table and $\#P$-hard for two tables.

 \section {Statistical constraints examples}  \label{cons}
A statistical constraint of dimension 1 states, for example, that the distribution of Visits per city $Q_1^s(c)$, is close (or equal) to the distribution $ {\mathsf d}_r(c)$ defined as:

$$ 
  {\mathsf d}_r(c)=
  \left[ {\begin{array}{c}
    L.V.: ~0.55 \\
    L.A.: ~0.25 \\
    S.F.: ~0.2
  \end{array} } \right]
$$

 \begin{figure}[ht]
\includegraphics[width=80mm]{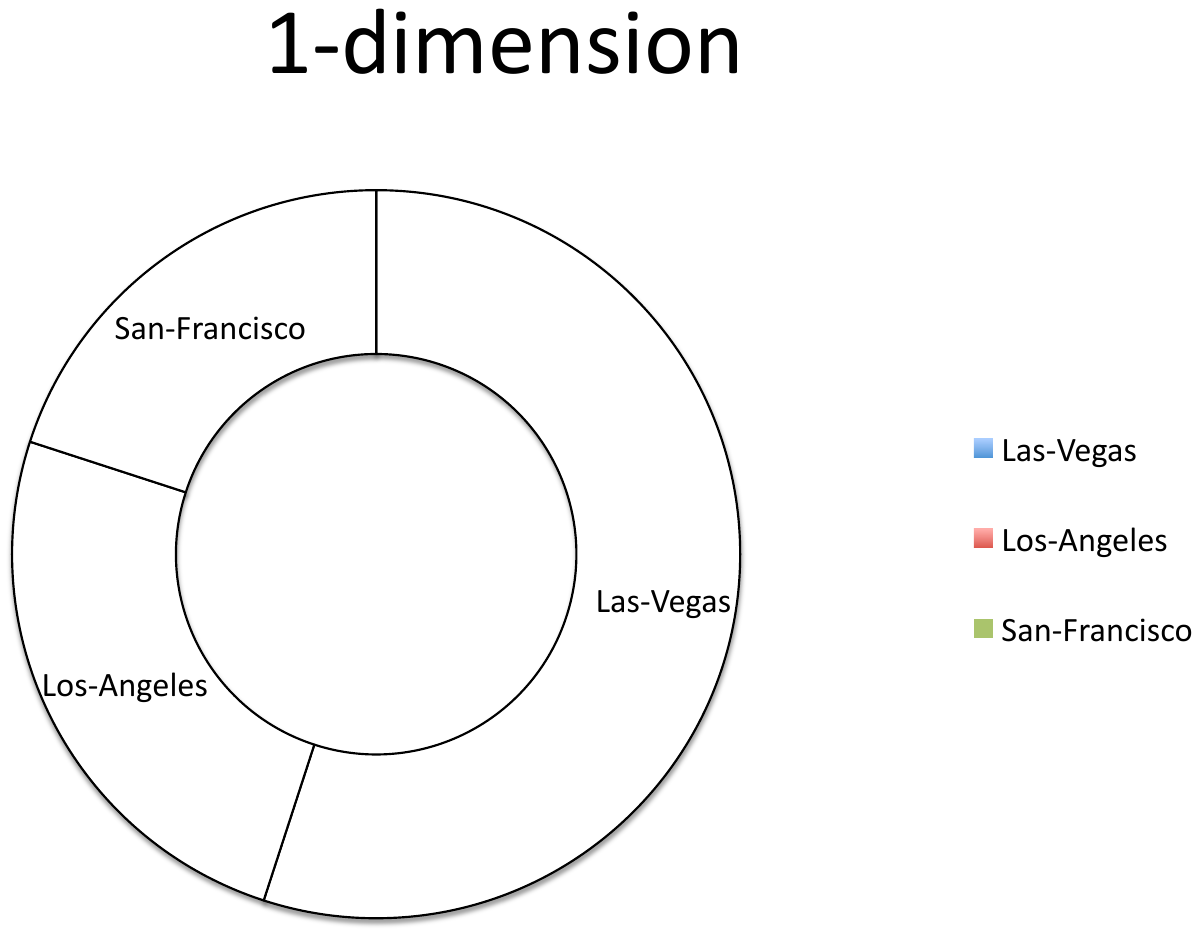}
\caption{Distribution ${\mathsf d}_r$ on Cities}
\label{dis1}
\end{figure}

This distribution $Q_1^s(c)$ obtained on the data of section \ref{bd-data} is different from the distribution ${\mathsf d}_r(c)$.  It will give some preference  for the correction of the key $C2$ in the Customer table. The second tuple of the table {\em Customer} will be preferred to the third.
For a statistical query of dimension two, let: 
$$ {\mathsf d}_2(sb,c)=
  \left[ {\begin{array}{ccc}
    0.5 &0.15&  0.1 \\
    0.05 & 0.1 &  0.1 \\
  \end{array} } \right]
$$
A constraint of dimension $2$ states that the statistical query $Q_2^s(sb,c)$ is close (or equal) to $ {\mathsf d}_2(sb,c)$. The values $B-, B+$ (Negative, Positive Balances) are the rows and the values ${\rm L.V., L.A, S.F.}$ are the columns.
The marginal distribution ${\mathsf d}_1(c) $ on Cities is obtained by summing the rows, and the marginal distribution ${\mathsf d}'_1(sb) $  on Sign-Balance is obtained by summing the columns.
 \begin{figure}[ht]
\includegraphics[width=80mm]{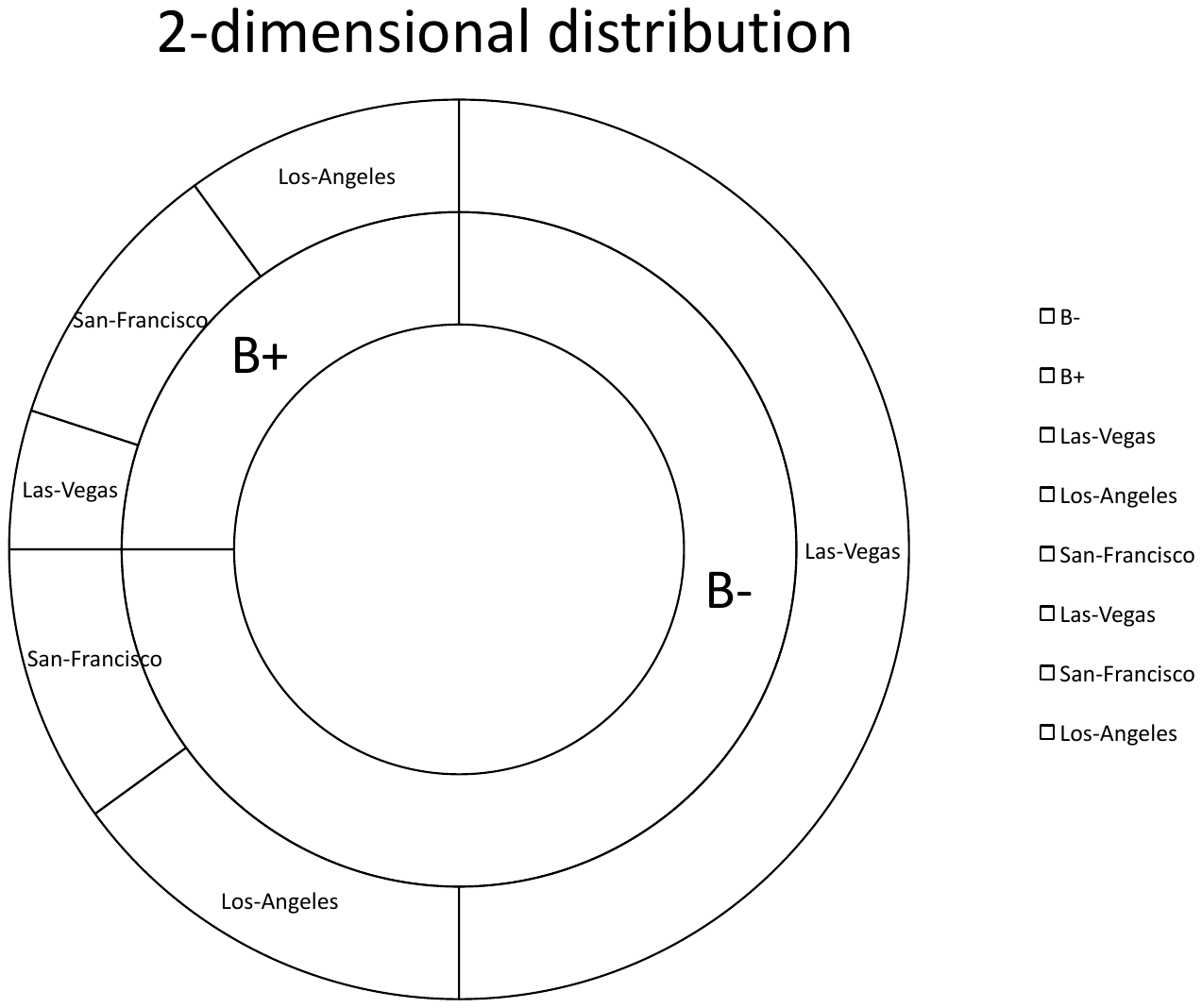}
\caption{Distribution ${\mathsf d}_2$ on Sign-Balance, Cities}
\label{dis2}
\end{figure}

 If we want the distribution
${\mathsf d}'_2(c, sb)$ with the first argument $c$ for ${\rm Cities}$ and the second argument 
$sb$ for ${\rm Sign-Balance}$, we take the transposed matrix:

\[
  {\mathsf d}'_2(c,sb)={\mathsf d}^t_2(sb,c)=
  \left[ {\begin{array}{cc}
    0.5 & 0.05 \\
    0.15& 0.1 \\
     0.1 & 0.1 \\
  \end{array} } \right]
\]
with the marginal ${\mathsf d}'_1(c)$ summing the columns. Conditional probabilities are taken as rows or columns: $ {\mathsf d}'_2(c ~\mid~ sb="-1")$ is the first column of ${\mathsf d}'_2(c,sb)$, renormalized.

$ {\mathsf d}'_2(c="L.V"  ~\mid~ sb="-1")= 0.5/0.75=2/3$. Symmetrically,
${\mathsf d}'_2(sb="-1"  ~\mid~ c="L.V")=0.5/0.55$.
Observe that ${\mathsf d}_1(c="L.V") =  0.55$  and ${\mathsf d}'_1(sb="-1")=0.75 $.
We can  verify Bayes's law: 

$ {\mathsf d}'_2(c="L.V"  \mid sb="-1")={\mathsf d}'_2(sb="-1"  \mid c="L.V")*{\mathsf d}_1(c="L.V") /  {\mathsf d}'_1(sb="-1"). $
 \subsection {Repairs for one dimensional constraint}  \label{1dim}
 
Assume the statistical constraint on  $Q_1^s(c)$ is: 
$$
Q_1^s(c)={\mathsf d}_r(c)=
  \left[ {\begin{array}{c}
    L.V.: 0.55 \\
    L.A.: 0.25 \\
    S.F.: 0.2
  \end{array} } \right]
  $$
  
  We need to only correct the error (key $C_2$ ) on the {\em Customer} table and $\Delta_{C2}=4$. We now define the probabilistic space. We  decompose the  distribution of Visits per City as a fixed matrix  $C$ on the certain tuples and a variable matrix $M_i$ which depends on the corrections. On our example:
  \[
C=
  \left[ {\begin{array}{c}
    L.V.: 2 \\
    L.A.: 1\\
    S.F.: 0
  \end{array} } \right]\]
  
  We need to correct $C_2$: for the first choice of Mary in L.V.:
  \[
M_1=
  \left[ {\begin{array}{c}
    L.V.: 4 \\
    L.A.: 0\\
    S.F.: 0
  \end{array} } \right]\]
In this case, we add $C$ and $M_1$ and renormalize to obtain:
\[
{\mathsf d}_1=
  \left[ {\begin{array}{c}
    L.V.: 6/7 \\
    L.A.: 1/7\\
    S.F.: 0
  \end{array} } \right]\] and $\dist({\mathsf d}_1,{\mathsf d}_r)\simeq 0.62$.
  
  For the second choice of Mary in S.F.:
   \[
M_2=
  \left[ {\begin{array}{c}
    L.V.: 0 \\
    L.A.: 0\\
    S.F.: 4
  \end{array} } \right]\]
In that case, we add $C$ and $M_2$ and renormalize to obtain:
\[
{\mathsf d}_2=
  \left[ {\begin{array}{c}
    L.V.: 2/7 \\
    L.A.: 1/7\\
    S.F.: 4/7
  \end{array} } \right]\] and $\dist({\mathsf d}_2,{\mathsf d}_r)\simeq 0.74$.
  
The probability for the first choice is: 
$$p_1=\frac{1}{c}\cdot \exp^{-\dist({\mathsf d}_1,{\mathsf d}_r)}\simeq \frac{1}{c}\cdot \exp^{-0.62}\simeq \frac{1}{c}\cdot 0.54$$

The probability for the second choice is: 
$$p_2= \frac{1}{c}\cdot \exp^{-\dist({\mathsf d}_1,{\mathsf d}_r)}\simeq \frac{1}{c}\cdot \exp^{-0.74}\simeq \frac{1}{c}\cdot 0.48$$

Hence $c=1.02$ and $p_1\simeq 0.53$ and $p_2\simeq 0.47$. As we only have one error, there are 2 repairs $R_1$ with probability $q_1=p_1$ and $R_2$ with probability $q_2=p_2$.

\subsection {Repairs for a two dimensional constraint}  \label{2dim}
 
Assume the 2-dimensional  distribution $Q_2^s $, as in section \ref{cqd} is :

$$
 Q_2^s(sb,c)= {\mathsf d}_{r,2}(sb,c)=
  \left[ {\begin{array}{ccc}
    0.5 &0.15&  0.1 \\
    0.05& 0.1 &  0.1 \\
  \end{array} } \right]
$$

The lines are the two {\em Balance sign} (B-, B+) and the columns are the 3 Cities (L.V., L.A., S.F.). For simplicity we refer  ${\mathsf d}_{r,2}$ as ${\mathsf d}_{2}$. The marginal on  Cities is:

\[
  {\mathsf d}_{1}(c)=
  \left[ {\begin{array}{ccc}
    L.V.:0.55 & L.A: 0.25 & S.F.: 0.20\\
  \end{array} } \right]
\]

It is precisely $ {\mathsf d}_{r}^t$ of section \ref{1dim}. We need to correct the errors in the {\em Customer} table and the {\em Account} table.  Recall that: 
$\Delta_{C2}=2$, 
$\Delta_{A3}=0$, $\Delta_{(C2, A3)}=2$. We correct $C2$ first.
We take the four cases, where we correct both tables and there are $4$ repairs.
Assume,  1st choice: $C2$ in $L.V.$ and 1st choice $A3$ is $+ ~(B+)$. The statistical query's result is:

\[
  {\mathsf d}_{1,1}=\frac{1}{7}
  \left[ {\begin{array}{ccc}
   
    4& 0 &  0 \\
    2&1&0
  \end{array} } \right]
\]

$$\dist( {\mathsf d}_{1,1},{\mathsf d}_2)\simeq 0.7$$
$$q_1=p_{1,1}=\frac{1}{c}\cdot \exp^{-1.12}=\frac{1}{c}\cdot 0.5$$

Assume,  1st choice: $C2$ in $L.V.$ and 2nd choice $A3$ is $-~(B-)$:

\[
  {\mathsf d}_{1,2}=\frac{1}{7}
  \left[ {\begin{array}{ccc}
      6& 0 &  0 \\
    0&1&  0\\

  \end{array} } \right]
\]

$$\dist( {\mathsf d}_{1,2},{\mathsf d}_2)\simeq 0.8$$
$$q_2=p_{1,2}=\frac{1}{c}\cdot \exp^{-0.8}=\frac{1}{c}\cdot 0.45$$

Assume,  2nd choice: $C2$ in $S.F.$ and 1st choice $A3$ is $+$:

\[
  {\mathsf d}_{2,1}=\frac{1}{7}
  \left[ {\begin{array}{ccc}
   2&0 &  2 \\
    0&1&  2\\
   
  \end{array} } \right]
\]

$$\dist( {\mathsf d}_{2,1},{\mathsf d}_2)\simeq 0.82$$
$$q_3=p_{2,1}=\frac{1}{c}\cdot \exp^{-0.82}=\frac{1}{c}\cdot 0.44$$

Assume,  2nd choice: $C2$ in $S.F.$ and 2nd choice $A3$ is $-$:

\[
  {\mathsf d}_{2,2}=\frac{1}{7}
  \left[ {\begin{array}{ccc}
  
    2& 0 &  4 \\
     0& 1&  0\\
  \end{array} } \right]
\]

$$\dist( {\mathsf d}_{2,2},{\mathsf d}_2)\simeq 1.02$$
$$q_4=p_{2,2}=\frac{1}{c}\cdot \exp^{-1.02}=\frac{1}{c}\cdot 0.36$$

\begin{figure}[ht]
\includegraphics[width=80mm]{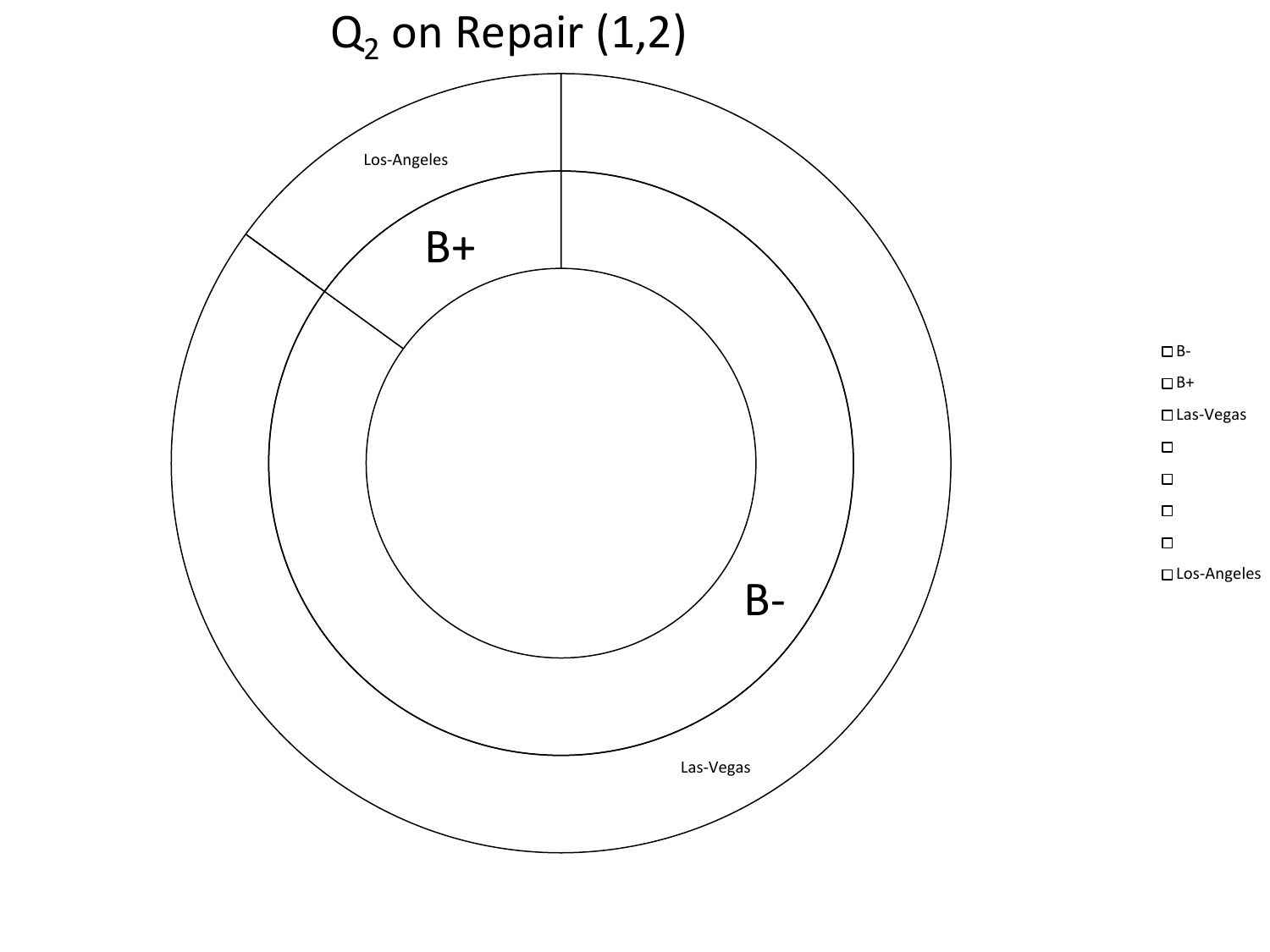}
\caption{Distribution ${\mathsf d}_{1,2}$, or $Q_2(sb,c)$  for the repair $(1,2)$}
\label{dis1-Q2}
\end{figure}

We conclude that $c=1.75$ and that there are  $4$ repairs with probabilities: $q_1=p_{1,1}=0.29, ~q_2= p_{1,2}=0.26,~ q_3=p_{2,1}= 0.25, ~q_4=p_{2,2}=0.20$. The distribution $Q_2$ for the repair $(1,2)$ is given by the matrix ${\mathsf d}_{1,2}$ and graphically represented in Figure \ref{dis1-Q2}.

 \section{Probabilistic relations with dependencies}\label{apr}
 In this section, we define the probabilistic space of repairs, by defining subrelations which include dependencies, based on partitions. In the case of key errors, if we select a tuple $t$, we will not select a different tuple $t'$ with the same key and hence introduce dependencies. This model  differs from the classical Probabilistic relations \cite{S21}, where tuples are selected independently.
 
 We first recall the classical model of Probabilistic  relations in section \ref{pror} and  the 
 partition model in section \ref{pam} before we define the  Probabilistic partition model in section \ref{ppam}.
 
  \subsection{Probabilistic relations}\label{pror}

 \begin{table}[ht]
  \begin{center}
\begin{tabular}{llll}
A & B &C  & proba \\\hline
a &b  & c  & 0.5 \\
 b&a  &  c & 0.8\\
 a&  b'& c  & 0.2\\\\
\end{tabular}\\

\caption{Probabilistic relation}\label{probar}
 \end{center}
\end{table}

Each tuple $t$ has a  probability $p_t$ and is taken independently, as in the table \ref{probar}. The probabilistic space $\Omega_r$ is defined by random relations
$\widehat{R} \subseteq R$, each with probability $$\prod_{t\in \widehat{R}} p_t \cdot \prod_{t\notin \widehat{R}}(1- p_t )$$

Let $p_1, p_2,...p_m$ the sequence of independent probabilities for the tuples $1,2,...m$.
 Given a boolean query $Q()$, the probability of $Q$ is 
$$Prob_{\Omega_r}[\widehat{R} \models Q() ]$$

When all the $p_i$ are equal to a fixed value $p$, we call this model the {\em Erd\"{o}s-Renyi} model, first introduced in \cite{E60} in the case of the complete graph $K_n$. In the  case that $p=1/2$ then  $\Omega_r$ is the uniform distribution on each $\widehat{R} $ and
$$Prob_{\Omega_r}[\widehat{R} \models Q() ]=\frac{\#\widehat{R}: \widehat{R} \models Q()  }{\#\widehat{R}}$$
In this case, the computation of the probability is reducible to counting models $\widehat{R} $ which satisfy $Q$.

There are many situations when we do not want to select the tuples independently, and it is possible with the {\em Probabilistic partition} model.


  \subsection{Probabilistic partitions}\label{pps}
  Let us first recall the partition model \cite{S87} and extend it to define Probabilistic partitions.
 \subsubsection{Partition model}\label{pam}
 The partition model \cite{S87} considers a table $T$ with different domains for the columns and  a domain $D=\{1,2,...n\}$ which labels each tuple. If $A$ is the domain of an attribute, the model defines a function $I$ such that for each element $a\in A$, $I(a)= D' \subseteq D$ where
 $i \in D'$ if $i$ is a label of a tuple $t$ and $t.A=a$. 
 In the table \ref{R-pp}, $I(a)= \{1,3,4\}$.  We then extend $I$ to subtuples.
 
  \begin{table}[h]
    \begin{center}
\begin{tabular}{llll}
&A & B &C   \\\hline
1&a &b  & c   \\
 2&b&a  &  c \\
 3&a&  b'& c  \\
 4& a & b''& c'\\\\
\end{tabular}\\

\caption{Table $T$ and its interpretation $I$}\label{R-pp}
  \end{center}
\end{table}

In the table \ref{R-pp}, the domains of $A$ and $B$ intersect and we need  a notation for subtuples.  We  distinguish $(a,\mbox{-},\mbox{-})$ as the subtuple $a$ of the first tuple, from $(\mbox{-},a,\mbox{-})$ as the subtuple $a$ of the second tuple where $\mbox{-}$ is a special symbol.  Similarly $(a,b,\mbox{-})$ represents the subtuple $(a,b) \in A*B$ of $T$ and $(\mbox{-},b,c)$ is the subtuple  $(b,c) \in B*C$ of $T$.

A partition model defines an interpretation $I \subseteq \{1,2,...n\}$ for each tuple and subtuple. $ I((a,\mbox{-},\mbox{-}))$ is the set of lines for which $ (a,\mbox{-},\mbox{-}))$ occurs in $T$
For the relation $T$ of table \ref{R-pp}, we have:
$$ I((a,\mbox{-},\mbox{-}))=\{1,3,4\}   \;\;\;\;\;\;\;\;\;\;~~~~~~ I((\mbox{-},a,\mbox{-}))=\{2\}$$
$$  \;\;\;\;\;\;I((b,\mbox{-},\mbox{-}))=\{2\}  \;\;\;\;\;\;\;\;\;\;\;\;\;\;\;\;\;~~~~~~  I((\mbox{-},\mbox{-},c))=\{1,2,3\}$$

By definition  $ I((a,b,\mbox{-}))=I((a,\mbox{-},\mbox{-})) \cap I((\mbox{-},b,\mbox{-}))$ and similarly for all tuples. Hence:
$$ I((a,b,\mbox{-}))=\{1\}=I((a,b,c))$$

In this model, Functional dependencies have a simple interpretation.
In table \ref{R-pp}, the dependency $A \rightarrow B$ can be simply interpreted as: for all 
 $(a,\mbox{-},\mbox{-})) \in A$ and $((\mbox{-},b,\mbox{-}))\in B$,  
if $I((a,\mbox{-},\mbox{-}))\cap I((\mbox{-},b,\mbox{-})) \neq \emptyset$ then $I((a,\mbox{-},\mbox{-}))\subseteq I((\mbox{-},b,\mbox{-}))$. In data warehouses, the functional dependencies can be composed and provide efficient solutions to OLAP queries \cite{S22}.

 \subsubsection{Probabilistic partition model}\label{ppam}
Consider the probabilistic space $\Omega_p$ defined by subsets $\widehat{D_i}$ of   $D=\{1,2,...n\}$ with an arbitrary  probability distribution $p$, i.e. $\sum_i p(\widehat{D_i})=1$. We naturally call
$\Omega_p$ a {\em probabilistic partition model}.

For example, let us assume that we want to enforce the Functional Dependency $A\rightarrow B$ which is not valid in table \ref{R-pp}. We select $3$ subsets $\widehat{D_i}$:
$$\{1,2\},  \{2,3\}, \{2,4\}$$ 
from $D$ with probability $1/2, 1/4, 1/4$.  
We select some tuples and simultaneously exclude some others, i.e. introduce dependencies. Let us show that this distribution can not be obtained
by independently selecting each tuple with an independent probability $p_i$.

\begin{lemma} \label{nopr}
There is no  sequence of probabilities $p_1, p_2,p_3,p_4$ in table \ref{R-pp}, such that the probabilistic 
space $\Omega_r$ is equal to  $\Omega_p$.

\end{lemma}
\begin{proof}
Assume there exists such probabilities $p_1, p_2,p_3,p_4$, towards a contradiction. Consider the subset $\{1,2,3,4\}$: it has probability $p_1*p_2*p_3*p_4*$ in $\Omega_r$ and $0$ in $\Omega_p$ which has only the subsets $\{1,2\},  \{2,3\}, \{2,4\}$. Hence one of the $p_i=0$. It can't be $p_1$ nor $p_2$ because of the subset $\{1,2\}$. It can't be 
$p_3$ because of the subset  $ \{2,3\}$ nor $p_4$ because of the subset  $ \{2,4\}$. Hence a contradiction.
\end{proof}

Let 
$\widehat{R_p}$ be the random relation  restricted to the random  $\widehat{D}$ tuples.

\begin{lemma} \label{pr}
Given the  probabilistic space $\Omega_r$ associated with a probabilistic relation defined by a sequence of probabilities $p_1, p_2,...p_m$, there is a  probabilistic space $\Omega_p$ which defines the same distribution.

\end{lemma}
\begin{proof}
Consider each independent  tuple $t$ labeled $i$. In the partition model  model, we generate $\widehat{D}$ with probability $p_i$ and $\widehat{D} -\{i\}$ with probability $1-p_i$.
Just observe that for each $\widehat{R} \subseteq R$, the probability  in $\Omega_r$ is exactly the same as the probability of $\widehat{R_p} \subseteq R$ in $\Omega_p$.
Consequently, for any boolean query $Q()$:

$$Prob_{\Omega_r}[\widehat{R} \models Q() ]=Prob_{\Omega_p}[\widehat{R_p} \models Q() ]$$
The probabilistic $\Omega_p$ defines the same distribution as $\Omega_r$.
\end{proof}


\medskip\noindent


  \subsection{Probabilistic partitions with different tables}\label{ppdt}

If we have $2$ tables, we introduce
two domains $D_1=\{1,2,...n_1\}$ for the first relation and $D_2=\{1,2,...n_2\}$ for the second relation. The probabilistic space $\Omega_p$ defines subsets of
$D_1 \times D_2$.

\begin{table}[ht]\label{2t}
\centering

\begin{minipage}{0.48\textwidth}
\centering
{\small Customer}

\begin{tabular}{| l l l l l |}
\hline
CID & CNAME & GENDER & CITY & \\
\hline
C1 & John & M & L.A. & $f_1$\\
\rowcolor{gray!20}
C2 & Mary & F & L.V. & $f_2$\\
\rowcolor{gray!20}
C2 & Mary & F & S.F. & $f_3$\\
C3 & Don & M & L.V. & $f_4$\\
C4 & Jen & F & L.A. & $f_5$\\
\hline
\end{tabular}

\end{minipage}
\hfill
 \begin{minipage}{0.48\textwidth}
\centering
{\small Account}

\begin{tabular}{| l l r r |}
\hline
ACCID & TYPE & BAL & \\
\hline
A1 & Checking & 900 & $f_6$\\
A2 & Checking & -1000 & $f_7$\\
\rowcolor{gray!20}
A3 & Saving & 1200 & $f_8$\\
\rowcolor{gray!20}
A3 & Saving & -100 & $f_9$\\
A4 & Saving & -300 & $f_{10}$\\
\hline
\end{tabular}

\end{minipage}
\caption{Two tables with $D_1=\{1,2,4,5\}$ and $D_2= \{6,7,8,10\}$}
\label{2t}
\end{table}

In the example of Table \ref{2t}, assume we want to maintain $CID$ and $ACCID$ as primary keys. There are four possible repairs. We can select the 
 following four subsets of
  $\widehat{D}\subseteq D_1 \times D_2$: 
  
  $(\{1,2,4,5\}\times  \{6,7,8,10\})$, $(\{1,2,4,5\}\times  \{6,7,9,10\})$,
  
$(\{1,3,4,5\}\times  \{6,7,8,10\})$, $(\{1,3,4,5\}\times  \{6,7,9,10\})$.\\
 
In the case of statistical constraints introduced in section \ref{sc-section}, there would be a non-uniform probability distribution $q$ for each of the repairs. This technique generalizes to an arbitrary number of tables.

\end{document}